\documentclass{scrartcl}

\usepackage[utf8]{inputenc}
\usepackage[T1]{fontenc}
\usepackage{authblk}

\usepackage{graphicx}
\usepackage{amsmath,amssymb,amsthm}
\usepackage{esint} 
\usepackage{enumitem,color}
\usepackage{comment}
\usepackage{hyperref}
\usepackage{makecell}
\numberwithin{equation}{section}

\usepackage{xstring}

\newtheorem{thm}{Theorem}
\newtheorem{prop}[thm]{Proposition}

\theoremstyle{definition}

\theoremstyle{remark}
\newtheorem{rem}{Remark}

\newcommand{\fig}[2]{\includegraphics[width=#1\textwidth]{#2}}

\def\Qs{{\scriptscriptstyle{Q}}}

\title{Loop model on random planar stuffed quadrangulations}
\author[$$]{Bertrand Duplantier\thanks{bertrand.duplantier@ipht.fr}}
\author[$$]{Emmanuel Guitter\thanks{emmanuel.guitter@ipht.fr}}
\affil[$$]{{\normalsize Université Paris-Saclay, CEA, CNRS, Institut de Physique
    Théorique, \par 91191 Gif-sur-Yvette,  \textsc{France} }}

\date{\today}

\begin{document}
\maketitle 
\begin{abstract} 
We study the rigid $O(n)$ loop model on planar stuffed quadrangulations, where, besides the usual 
quadrangular faces, cylindrical cells with two boundaries of length two are allowed, acting as bridges 
between planar blocks arranged in a tree-like fashion. We show that the generating functions of this model 
follow from  those of the usual rigid loop model, solved by Borot, Bouttier and Guitter, through 
a rescaling of the face weights fixed by a self-consistency condition. This substitution relation allows 
us to transport the known exact results to the full (three-dimensional) space of parameters. The phase diagram 
is organized around three critical surfaces, of dense, pure gravity and tree-like nature, which meet pairwise 
along three critical lines: a dilute line and two lines, which we call dual, whose string susceptibility exponents are related by Liouville quantum duality to those of the dense and pure gravity phases. The three lines
meet at a triple point whose string susceptibility exponent is dual to that of the dilute critical point of the loop model. 
The dense surface and the dilute line are obtained exactly for all $n$, the two other surfaces at first order in $n$, 
and the complete phase diagram is given explicitly in the limit of vanishing $n$. 
 \end{abstract}

\section{Introduction}
\label{sec:intro}

Loop models on random maps form a classical chapter of two-dimensional quantum gravity. 
Since the pioneering works on the $O(n)$ model on random lattices~\cite{1988PhRvL..61.1433D,GAUDIN-KOSTOV,Kostov89,DUPLANTIER-KOSTOV1989, KostovStaudacher92, EYNARD-ZINN,
EynardKristjansen95,zbMATH02154242}, it has been known that decorating random maps 
with self- and mutually avoiding loops, each
loop receiving a weight $n\in[0,2]$, gives access to a continuous family of universality classes beyond that of pure 
gravity, with a phase diagram displaying a \emph{dense} critical phase and a \emph{dilute} critical point, for which the
string susceptibility exponent $\gamma_{\text{str}}$ varies continuously with $n$. Loop models were first solved by 
matrix integral techniques, and the corresponding critical exponents match, via the KPZ relations \cite{MR947880,MR981529,MR1005268,2009arXiv0901.0277D,DuplantierSheffield2011,PSS:8474530}, 
those of the $O(n)$ model on a regular lattice \cite{zbMATH03959008}.

\medskip
A different and more combinatorial point of view was developed in~\cite{BBG12} -- see also \cite{BBG12b,BBG12c}. 
There, it was recognized that,
in the planar case, the $O(n)$ loop model can be rephrased as a model of maps \emph{without} loops but 
with \emph{large faces}: cutting a configuration along its outermost loops produces a \emph{gasket},
which is a map whose faces of arbitrarily large degree replace the erased loops and their content. 
The gasket is distributed according to a Boltzmann measure whose face weights are determined by a fixed point condition
inherited from some proper \emph{substitution relation} satisfied by the generating functions of the model with a boundary.
In this language, the dense and dilute critical points of the loop model correspond to \emph{non-generic} critical points 
of planar maps where the face degree distribution acquires a fat tail: this is precisely the
regime of the stable maps of Le Gall and Miermont~\cite{LeGallMiermont11}. For the so-called \emph{rigid} loop model on
quadrangulations, where the loops cross each visited quadrangle through opposite
sides, the phase diagram was obtained exactly in~\cite{BBG12}: a non-generic
critical line (dense phase, $\gamma_{\text{str}} = -b/(1-b)$ with $n = 2\cos\pi b$, $b\in [0,1/2]$)
joins a generic critical line (pure gravity, $\gamma_{\text{str}} = -1/2$) at the
dilute critical point ($\gamma_{\text{str}} = -b$).

\medskip
Further refined, combinatorial and probabilistic, studies appeared on the  $O(n)$ loop model and Boltzmann planar maps in \cite{BuddChen19,ChenCurienMaillard2020,BorotBouttierDuplantier2023,AidekonDaSilvaHu2026}. 
In a different perspective, Fortuin-Kasteleyn FK($q\in [0,4]$) cluster decorated  planar maps and their scaling limit to Liouville quantum gravity have been studied in \cite{MR3901640,MR3661659}, by combining the bijective approaches of Mullin \cite{Mullin1967}, Bernardi \cite{Bernardi2008} and Sheffield \cite{MR3572324}, and the mating of trees approach \cite{DMS14,MR4619311}. This gives in particular, through the gasket decomposition of \cite{BBG12,BBG12b}, a detailed access to the scaling limits of the \emph{compact phase} of the $O(n=\sqrt{q})$ loop model on planar \emph{triangulations} \cite{BerestyckiDaSilva2025,DaSilvaHuPowellWong2025}.
 
\medskip
A substitution mechanism, similar to the above gasket decomposition,  governs another family of models,
that of \emph{stuffed maps}~\cite{zbMATH06337014}, where some elementary cells are not
disks but surfaces of higher topology, \emph{e.g.}, cylinders. In the planar case, the
simplest such model is obtained from quadrangulations by allowing elementary
cylindrical cells with two boundaries of length two, which act as bridges
between planar blocks arranged in a tree-like fashion. As explained in~\cite{DG26}, this model is, by map
duality, equivalent to the model of tetravalent maps with ``touching''
interactions introduced by Das, Dhar, Sengupta and Wadia~\cite{1990MPLA....5.1041D}, 
one of the simplest instances (see also \cite{1992PhLB..286..239J,1992PhLB..296..323K,1992MPLA....7.3081K}) of the
touching random surfaces of Klebanov~\cite{1995PhRvD..51.1836K,1995NuPhB.434..264K}. Depending on
the weight $u$ attached to the cylindrical cells, the model displays a (subcritical) pure gravity phase 
($\gamma_{\text{str}} = -1/2$), a (supercritical) tree 
phase ($\gamma_{\text{str}} = 1/2$) where the blocks proliferate and the maps
degenerate into branched polymers, and a \emph{dual} critical point at which the two phases
meet, with $\gamma_{\text{str}} = 1/3$. As discussed in~\cite{DG25,DG26},
the subcritical and critical string susceptibility exponents are related 
by the involutive Liouville quantum duality relation, $(1-\gamma_{\text{str}})(1-\gamma_{\text{str}}')=1$, \emph{i.e.}, 
$\gamma_{\text{str}}'=\gamma_{\text{str}}/(\gamma_{\text{str}}-1)$.
As we shall see, in the gasket language of~\cite{BBG12}, a cylindrical cell is nothing but a face of degree two of 
the gasket whose weight is again fixed by a substitution relation, now involving the generating function
of the stuffed model itself with a boundary of length two.

Note that, by transferring the weight of cylindrical cells to their incident blocks, the stuffed map model belongs to the 
general class of \emph{block-weighted random maps}, in which maps are canonically decomposed
into blocks attached to each other in a tree-like fashion, each block receiving a weight $u$. 
The existence of a phase transition between a regime with a single macroscopic block and a tree-like regime of small blocks 
was first exhibited by Fleurat and Salvy for general maps with $2$-connected blocks \cite{FS24}, then for tree-rooted
maps in \cite{AFZ24} -- see also
\cite{ZSPhD} for a unified study. 
The underlying trichotomy (subcritical, critical with a stable-tree limit, supercritical with condensation of a
macroscopic block, in the nomenclature of \cite{Janson12}) is classical for simply generated trees and was established for general block weights 
in the survey \cite{Stufler20}. The identification of the critical exponents at the transition with those of the ``dual branch'' of 
Liouville quantum gravity was made in \cite{DG25}, and the Das et al.\ model was shown in \cite{DG26} 
to be an instance of this general scheme.

\medskip
Since both the loop models and the stuffed map models are governed by substitution relations 
of the same nature, it is natural to combine them, \emph{i.e.}, study \emph{loop models on stuffed maps}.
This is the purpose of the present paper where we consider the simplest such model, namely that of rigid loops on
planar stuffed quadrangulations, with weights $g$ and $h$ per unvisited and
visited quadrangle, $u$ per (unvisited) cylindrical cell, and, of course, $n$ per loop. Note that
we mainly consider here the simplest extension of the loop model where we \emph{do not allow loops to visit the cylindrical cells}, 
so that a given loop always stays in the same block. At the end of the paper, we briefly extend the analysis to 
the more general case where the loops are allowed to wander from block to block.

\medskip
Our main observation is that the two substitution relations do not merely coexist but
\emph{compose} in the following sense: the generating functions of the model with cylindrical cells are obtained from
those of the model without cylindrical cells ($u=0$) by a simple rescaling of the parameters, $(g,h)\mapsto(g/a^2,h/a)$, where 
$a = 1 - u\, F_1(g,h,u)$ (Proposition~\ref{prop:subst} below), with $F_1$ the generating function of
the complete model with a boundary of length $2$. This allows us to transport the exact 
results of~\cite{BBG12} ($u=0$) to the full
three-dimensional parameter space $(g,h,u)$ and to describe the phase diagram of the model at fixed  $n\in[0,2]$.
This diagram is organized around three critical surfaces: a \emph{non-generic} (dense) \emph{critical 
surface} $\mathcal N$ inherited from the
dense critical phase of the loop model, a \emph{tree critical surface} $\mathcal T$ inherited from the tree phase of the 
stuffed model, 
together with a \emph{generic} (pure gravity) \emph{critical surface} $\mathcal G$. 
These surfaces meet pairwise along three critical lines: 
the \emph{dilute critical line} $\mathcal N\cap\mathcal G$, and two lines $\mathcal N\cap\mathcal T$ and
$\mathcal G\cap\mathcal T$ which we call \emph{dual non-generic} and \emph{dual generic}, as their
exponents are the Liouville duals of those of $\mathcal N$ and $\mathcal G$ respectively.
The three critical lines meet at a \emph{triple point} whose exponent $\gamma_{\text{str}} = b/(1+b)$ is dual
to that, $\gamma_{\text{str}}=-b$, of the dilute critical phase. We first give a fully explicit description of the complete 
phase diagram in the limit $n\to0$, which displays a remarkable symmetry $u\leftrightarrow 3g$. 
For all $n$, we obtain an exact parametrization of
the surface $\mathcal N$ and of the dilute line, whereas a similar parametrization
of the surfaces $\mathcal G$ and $\mathcal T$ is reached at first order in $n$ only.

\medskip
The paper is organized as follows. Section~\ref{sec:model} recalls the rigid loop model on planar quadrangulations 
and the results of~\cite{BBG12} that we shall need
(Section~\ref{sec:generalities}), then introduces stuffed quadrangulations and
establishes the fundamental substitution relation of Proposition~\ref{prop:subst} (Section~\ref{sec:substitution}).
Section~\ref{sec:stuffedquads} treats stuffed quadrangulations without loops and recovers the phase diagram
of~\cite{1990MPLA....5.1041D} -- see also \cite{DG26} -- in the language of the substitution approach.
Section~\ref{sec:stuffedquadswloopsn0} combines the results of the two previous sections to give the complete 
phase diagram of the model in the $n\to0$ limit. Section~\ref{sec:stuffedquadswloops} deals with arbitrary $n\in [0,2]$: 
equations for the non-generic critical surface and the dilute critical line are obtained in Section~\ref{sec:surfaceN}. 
We then get the location of the generic critical surface at first order in $n$ in Section~\ref{sec:surfaceG}, as well as
that of the tree critical surface in Section~\ref{sec:surfaceT}, where we also discuss the non-generic and generic
dual critical lines and the triple point. The resulting phase
diagram is presented in Section~\ref{sec:conclusion} with the corresponding values of the string susceptibility exponent. 
Section~\ref{sec:discussion} gives a brief discussion of a natural extension of the model where loops are now allowed
to cross the cylindrical cells and visit several blocks. 
Two appendices gather properties of stuffed quadrangulations without loops which are easily obtained from
the substitution approach: the derivation of the singular behavior of the generating function for 
rooted stuffed quadrangulations in Appendix~\ref{app:A}, and their \emph{canonical} partition function,
together with the density of cylindrical cells and the size of the root block in Appendix~\ref{app:B}.

\section{The model}
\label{sec:model}
\subsection{Rigid loop model on random planar quadrangulations: reminders}
\label{sec:generalities}
We consider the model of \emph{rigid} loops on random quadrangulations introduced in \cite{BBG12}. A configuration of the model 
consists of a rooted planar quadrangulation, \emph{i.e.}, a planar map with a marked oriented edge and all of whose faces 
have degree four. The quadrangulation is equipped with a number of closed self- and mutually avoiding loops which live 
on the dual map, hence visit some or all of the quadrangular faces. The loops are rigid in the sense that they enter and exit each 
visited quadrangle through two opposite sides. A configuration receives:
\begin{itemize}
\item[-]{a weight $g$ per unvisited face,}
\item[-]{a weight $h$ per visited face,}
\item[-]{a weight $n$ per loop, with $0\leq n\leq 2$.}
\end{itemize}
As in \cite{BBG12}, we also consider configurations of quadrangulations \emph{with a boundary} where we release 
the constraint on the degree of the root face, that is the face lying on the left of the root edge. The root face is required
to be unvisited by the loops and receives no weight. Assuming $n$ fixed, we then call $F_k:=F_k(g,h)$ the generating 
function of such quadrangulations with a \emph{boundary of length $2k$}, that is for which the degree of the root face is 
$2k$ (this degree is necessarily even).

\paragraph{Gasket decomposition.}
Erasing the \emph{outermost} loops, as viewed from the root edge, and the corresponding visited faces, as well
as all the (visited or not) faces in the interior of these loops, we obtain a rooted bipartite map called the \emph{gasket},
made of some of the original unvisited quadrangles together with faces of degree $2k$, $k\geq 1$, 
replacing the original outermost loops
of length $2k$ and their contents. To recover the weight of the original configurations with loops, the newly created faces of
degree $2k$ must receive the weight $n\times h^{2k}\times F_k$ where the three factors account respectively for the loop itself,
the removed quadrangles visited by the loop, and the interior of the loop, viewed as a quadrangulation with a boundary of 
length $2k$. Altogether, the faces of degree $2k$ of the gasket receive the weight $g_k$ given by:      
\begin{equation}
g_k=g\, \delta_{k,2}+nh^{2k}\, F_k, \quad k\geq 1.
\label{eq:gk}
\end{equation}
Using standard results for the combinatorics of rooted bipartite maps with prescribed face weights $(g_k)_{k\geq 1}$ 
\cite{BDG04}, the generating functions $F_k$ can be obtained via the gasket decomposition as the solution of
\begin{equation}
 F_k=\binom{2k}{k}\int_0^1R(v)^k\, dv, \quad R(v)=v+\sum_{k\geq 1}g_k\binom{2k-1}{k}R(v)^k,
 \label{eq:Fk}
 \end{equation}
 where $2v(R(v)-v)$ enumerates rooted map configurations with an extra marked vertex, and with an additional 
 weight $v$ per vertex. Equations \eqref{eq:gk} and  \eqref{eq:Fk} form a closed system which determines
$R(v)$ and the $F_k$'s in a self-consistent way as power series in $g$ and $h$.
 
\paragraph{Linear integral equation.}
It is interesting to invert the map $v\mapsto R(v)$ upon writing \eqref{eq:Fk} as 
\begin{equation}
v(R)=R-\sum_{k\geq 1}g_k\binom{2k-1}{k}R^k, \quad F_k=\binom{2k}{k}\int_0^{R_1}R^k\,v'(R) dR
\end{equation}
with $R_1:=R(1)$.
By differentiating with respect to $R$ and expressing $g_k$ via \eqref{eq:gk}, we obtain (using 
$\binom{2k-1}{k}=\tfrac{1}{2}\binom{2k}{k}$) the following linear integral equation for $v'(R)$:
\begin{equation}
v'(R)=1-6gR-\frac{n}{2}\sum_{k\geq 1}k\binom{2k}{k}^2h^{2k}R^{k-1}\int_0^{R_1}\tilde{R}^k\,v'(\tilde{R}) d\tilde{R}.
\end{equation}
This equation is best expressed by using the reduced variables
\begin{equation}
x:=\frac{R}{R_1}, \quad y:=\frac{\tilde{R}}{R_1}, \quad f(x):=v'(R), \quad \rho:=6g R_1, \quad \tau:=4hR_1, 
\label{eq:reduced}
\end{equation}
namely
\begin{equation}
\begin{split}
f(x)&=1-\rho x-\frac{n}{2}\int_0^1 dy f(y) \tau^2 y \sum_{k\geq 1} k\, w_k (\tau^2xy)^{k-1}, 
\quad w_k=\frac{1}{16^k}\binom{2k}{k}^2, \\
&=1-\rho x-n\, \frac{\tau^2}{8}\int_0^1 dy f(y)  y\ _2F_1\left(\frac{3}{2},\frac{3}{2};2;\tau^2xy\right).  \\
\end{split}
\label{eq:eqforf}
\end{equation}
Once $f(x)$ is known, the desired generating functions are then deduced from it via\footnote{The
first equation comes from $1=v(R_1)=\int_0^{R_1}v'(R)dR=R_1\int_0^1f(x)dx$.}:
\begin{equation}
R_1=\frac{1}{\int_0^1 f(x)dx}, \qquad F_k=\binom{2k}{k} \frac{\int_0^1x^k f(x)dx}{\left(\int_0^1f(x) dx \right)^{k+1}}.
\label{eq:fromf}
\end{equation}

\begin{figure}[h]
  \centering
  \fig{.6}{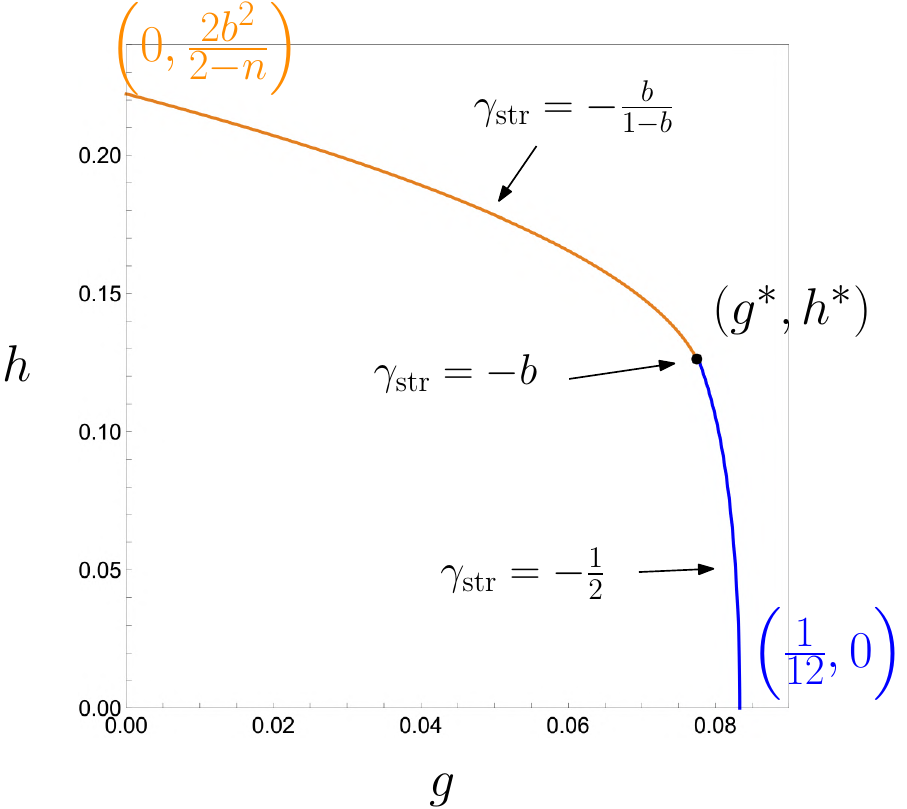}
   \caption{The critical lines in the $(g,h)$ plane for rigid loops on quadrangulations -- here for $n=1$ ($b=1/3$). 
   The non-generic, dense critical line \eqref{eq:nongenline}
   in orange, characterized by $\tau=4hR_1=1$, meets the generic critical line in blue, characterized by $f(1)=0$,
   at the dilute critical point $(g^*,h^*)$ of \eqref{eq:ghstar}.
   The values of the so-called string susceptibility exponent $\gamma_{\text{str}}$ are indicated for each phase.}
    \label{fig:diagu0n1}
\end{figure}

\paragraph{Exact phase diagram.} The phase diagram in the $(g,h)$ plane of the rigid loop model for a
fixed $n$, $0\leq n \leq 2$, was obtained in \cite{BBG12}. As illustrated in Figure~\ref{fig:diagu0n1}, 
it displays a so-called non-generic critical
line, also referred to as the \emph{dense} critical line, characterized by $\tau=1$, together with a so-called
generic critical line,  characterized by $f(1)=0$. The two lines meet at the so-called \emph{dilute} critical
point $(g^*,h^*)$.  
More precisely, setting
\begin{equation}
n=2\cos(\pi b), \quad 0\leq b\leq \frac12, 
\label{eq:nbparam}
\end{equation}
the dense critical line is a portion of the parabola\footnote{The $n=2$ case is obtained as the $n\to 2$ 
finite limit of the various expressions, with $b^2=\tfrac{1}{\pi^2}(2-n) + \mathcal{O}((2-n)^{2})$.}
\begin{equation}
g=\frac{3}{2+b^2}\left(h-\frac{2-n}{2b^2}h^2\right)
\label{eq:nongenline}
\end{equation}
joining the fully-packed loop critical point $(g=0,h=2b^2/(2-n))$ to the dilute fixed point
\begin{equation}
(g^*,h^*)=\left(\frac{3b^2(2-b)^2}{2(2-n)(b^2-2b+3)^2},\frac{b^2(2-b)^2}{(2-n)(b^2-2b+3)}\right).
\label{eq:ghstar}
\end{equation}
Along the non-generic critical line, we have $\tau=4 h R_1=1$, hence
\begin{equation}
R_1=\frac{1}{4h}.
\label{eq:nongenhR1}
\end{equation}
As for the generating function $F_1$ \emph{along the non-generic
critical line}, expressed in the variable $h$ only, it reads explicitly\footnote{This
is obtained from the explicit expression of the resolvent $W(\xi)$ along the non-generic critical line, 
as given in \cite[Sections 6.1 and 6.2]{BBG12}. The generating function 
$F_1$ is obtained as the coefficient of $1/\xi^3$ in the expansion of $W(\xi)$ at large $\xi$.}:
\begin{equation}
F_1=\frac{8(2-n)(1-b^2)^2h-C_b}{3(2+b^2)(4-n^2)h^2}, \quad C_b=4b^6-32b^4+58b^2-12+3n(2+b^2).
\label{eq:explicitF1}
\end{equation}
The precise location of the generic critical line is given in \cite[Sections 6.3 and 6.4]{BBG12}, in some parametric way involving
elliptic functions. It connects the dilute fixed point $(g^*,h^*)$ to the critical point
$(g=1/12,h=0)$ of pure quadrangulations without loops.

\bigskip
\begin{rem} \label{rem:n0} For $n\to 0$ ($b\to 1/2$), the dilute point is at $(g^*,h^*)=(1/12, 1/8)$ so that the generic critical line
is the vertical segment: $g=1/12$, $0\leq h \leq 1/8$. The non-generic critical line $g=\frac{4}{3}(h-4h^2)$ is the solution of 
$\tau=4h R_1=1$, with $R_1=1+3 g R_1^2$, where we recognize the equation for the generating function $R_1$
of pure (without loops) quadrangulations (\emph{i.e.}, $g_k=g\delta_{k,2}$). 
\end{rem}

\subsection{Stuffed quadrangulations and substitution relation}
\label{sec:substitution}
\begin{figure}[h]
  \centering
  \fig{.6}{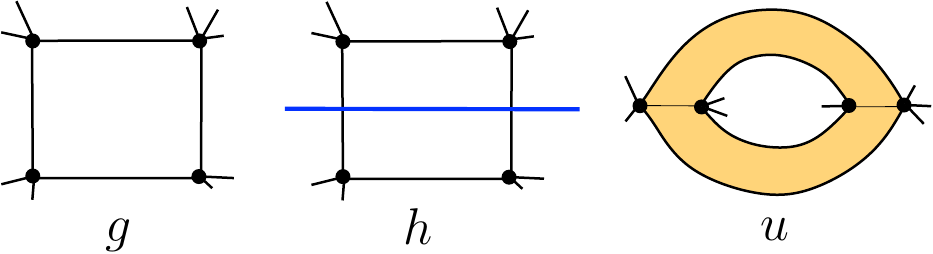}
   \caption{The three types of elementary cells in a stuffed quadrangulation with loops: unvisited quadrangles (weight $g$),
   visited quadrangles (weight $h$) and annuli (weight $u$).}
    \label{fig:cells}
\end{figure}
Here we wish to generalize the rigid loop model above to \emph{stuffed} random quadrangulations defined as follows
(see \cite{zbMATH06337014} for a general definition of stuffed maps): the elementary cells in a regular 
quadrangulation are four-valent faces with the topology of a disk. In stuffed quadrangulations, we also use a new 
type of elementary cells, which we call \emph{annuli}, made of two \emph{special} quadrangles\footnote{These
quadrangles are important to correlate the two boundaries of the annulus and prevent the cylinder from
having the half-twist as homeomorphism. Alternatively, for planar surfaces, we may, as was done in \cite{DG26},
use annuli formed of empty cylinders with bicolored vertices.} glued together so as to form a topological cylinder
with two boundaries of length two, see Figure~\ref{fig:cells}.
Removing the annuli in a stuffed quadrangulation disconnects the map into several connected components, 
which we call \emph{blocks}, and which may be viewed as maps 
with faces of degree four and two, the annuli serving as bridges linking these blocks
along their \emph{two-valent} faces. We consider here \emph{planar stuffed quadrangulations}, for which we
demand that the global topology of the obtained surface is that of the sphere:
this implies that (i) all the blocks are planar maps and (ii) the bridge connections by the annuli are such that the blocks are arranged into a \emph{tree-like structure}. 
\medskip

\begin{figure}[h]
  \centering
  \fig{.4}{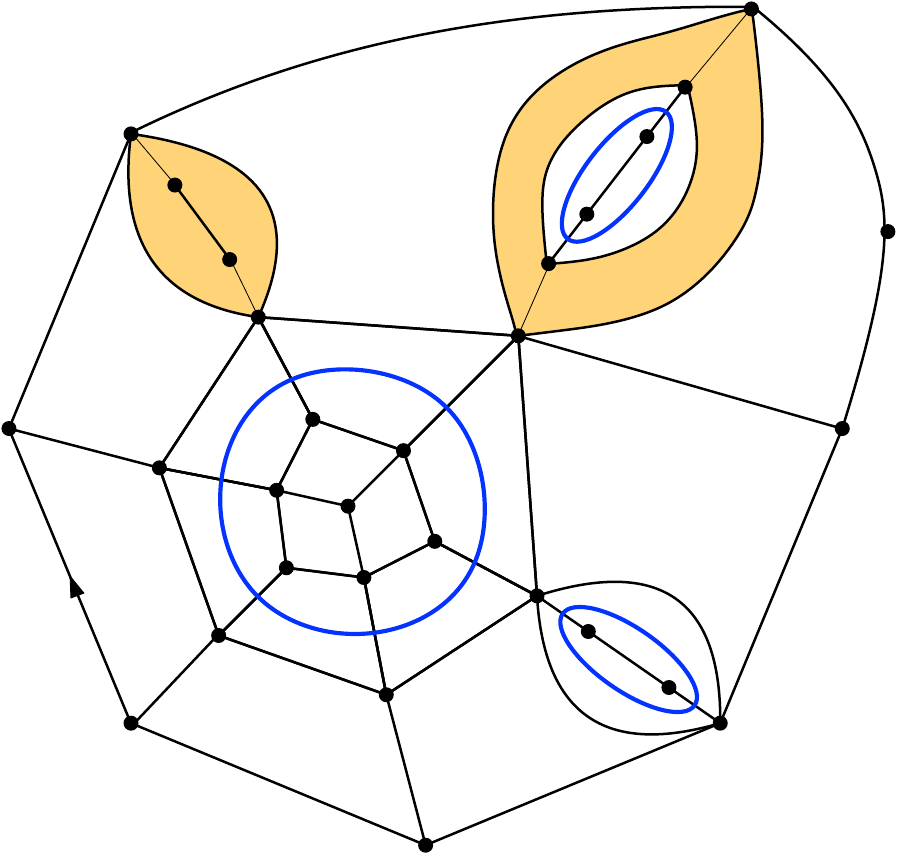}
   \caption{An example of a rooted planar stuffed quadrangulation with loops, with a boundary of length $8$.
   It has $3$ loops and is made of $10$ unvisited quadrangles, $10$ visited quadrangles and two annuli, hence
   contributes $u^2n^3g^{10}h^{10}$ to $F_4$.}
    \label{fig:stuffedquad}
\end{figure}

We again equip our stuffed quadrangulations with self- and mutually avoiding rigid loops, with the requirement that 
the loops \emph{do not visit} the annuli. The weights for loops, unvisited
and visited quadrangles are $n$, $g$ and $h$ as before. In addition, a configuration receives\footnote{Note that the
special quadrangles forming the annulus do not receive the weight $g$. The weight $u$ is per annulus as a whole.}:
\begin{itemize}
\item[-]{a weight $u$ per annulus.}
\end{itemize}
Assuming $n$ fixed, we call again $F_k=F_k(g,h,u)$ the generating function of rigid loops on planar stuffed 
quadrangulations with a boundary of length $2k$ -- see Figure~\ref{fig:stuffedquad}. 
We may now apply our gasket decomposition to the root block, 
which is the block containing the root edge. This results as before in a bipartite map whose faces
are (i) regular unvisited quadrangles, (ii) faces of degree $2k$ replacing the erased outermost loops and their content, 
and (iii) diangles (faces of degree two) replacing the annuli attached to the root block and their content,
that is the stuffed quadrangulation with loops attached to the non-root boundary of the annulus. 
In order to reproduce the correct configurational weight, each diangle must receive the weight $u\times F_1$,
where the two factors correspond respectively to
the weight $u$ for the annulus attached to the diangle and the weight $F_1$ for the part
of the stuffed map attached to the other boundary of the annulus, viewed as a planar stuffed 
quadrangulation with loops, with a boundary of length two. 
The equivalent weights \eqref{eq:gk} are therefore modified accordingly into:
\begin{equation}
g_k=u\, F_1\, \delta_{k,1}+g\, \delta_{k,2}+nh^{2k}\, F_k, \quad k\geq 1.
\label{eq:gku}
\end{equation}
Note that the model of rigid loops on regular (\emph{i.e.}, non stuffed) planar quadrangulations is recovered by simply setting $u=0$.
\begin{prop}[Substitution relation]
\label{prop:subst}
For all $k\geq 1$, we have the substitution relation:
\begin{equation}
F_k(g,h,u) = a^{-k}\,F_k\left(\frac{g}{a^2},\frac{h}{a},0\right), \quad a:= 1-u F_1(g,h,u).
\label{eq:subst}
\end{equation}
\end{prop}

\begin{proof}
With the new weights \eqref{eq:gku}, Equation \eqref{eq:Fk} becomes
\begin{equation}
\begin{split}
R&= v + (u +n h^2) F_1\,R + (g+nh^4F_2)\, 3R^2 + \sum_{k\ge3} n h^{2k} F_k\binom{2k-1}{k}R^k, 
\\ &\hbox{with}\quad  F_k=\binom{2k}{k}\int_0^1R^k\, dv.\\
\label{eq:Rvughn}
\end{split}
 \end{equation}
Moving the term $u F_1 R$ on the left hand side and setting 
\begin{equation}
\hat{R} := a\, R,
\end{equation}
with $a= 1-u F_1$, we
can rewrite this equation as
\begin{equation}
\begin{split}
\hat{R}&= v + n h^2F_1\frac{\hat{R}}{a} + (g+nh^4F_2)\, 3\, \frac{\hat{R}^2}{a^2} + \sum_{k\ge3} 
n h^{2k}F_k\binom{2k-1}{k}\frac{\hat{R}^k}{a^k}\\
&=  v + n\left(\frac{h}{a}\right)^2 \hat{F}_1\,\hat{R} +\left(\frac{g}{a^2}+n\left(\frac{h}{a}\right)^4\hat{F}_2\right)\, 3\hat{R}^2 + 
\sum_{k\ge3}  n\left(\frac{h}{a}\right)^{2k}\hat{F}_k\binom{2k-1}{k}\hat{R}^k \\
&\hbox{with}\quad \hat{F}_k:=a^k F_k=a^k \binom{2k}{k} \int_0^1R^kdv=\binom{2k}{k} \int_0^1\hat{R}^k dv.\\
\end{split}
\label{eq:Rhat}
\end{equation}
Setting $\hat{g}=g/a^2$ and $\hat{h}=h/a$, we recognize that $\hat{R}$ and $\hat{F}_k$ satisfy 
the closed system \eqref{eq:gk}-\eqref{eq:Fk} of Section~\ref{sec:generalities} for rigid loops on regular quadrangulations 
($u=0$) with the weights $\hat{g}$ and $\hat{h}$ for unvisited and visited quadrangles respectively. 
Equation \eqref{eq:subst} follows.
\end{proof}

From now on, we will use the notations
\begin{equation}
\hat{R}(\hat{g},\hat{h}):=R(\hat{g},\hat{h},0),\quad \hat{F}_k(\hat{g},\hat{h}):=F_k(\hat{g},\hat{h},0).
\label{eq:notation}
\end{equation}
Writing \eqref{eq:subst} for $k=1$ as $a=1-u F_1(g,h,u)=1-u\, a^{-1} \hat{F}_1(\hat{g},\hat{h})$, we obtain the
following parametrization in $\hat{g}$, $\hat{h}$ and $a$:
\begin{equation}
u=\frac{a(1-a)}{\hat{F}_1(\hat{g},\hat{h})}, \quad g = a^2\hat{g}, \quad h =a\, \hat{h},\quad 
F_k(g,h,u) = a^{-k}\,\hat{F}_k(\hat{g},\hat{h}).
\label{eq:ua}
\end{equation}
Note that, due to \eqref{eq:notation}, only generating functions $F_k$ taken at $u=0$ appear in this parametrization. 

\paragraph{Criticality.} 
At fixed $g$ and $h$, increasing $u$ from $u=0$ amounts to decreasing $a$ from $a=1$, with the point 
$(\hat{g},\hat{h})$ moving along the parabola $\hat{g} = (g/h^2)\,\hat{h}^2$. From the substitution relation \eqref{eq:subst},
or equivalently \eqref{eq:ua}, we can expect two sources of criticality as $a$ decreases: first, the model 
becomes critical if the point $(g/a^2,h/a)$ reaches one of the critical (generic or non-generic) lines of the model 
at $u=0$, as described in Section~\ref{sec:generalities}.  The critical properties of the corresponding stuffed map are 
then identical to those of the reached critical point $(\hat{g},\hat{h})$. This mechanism generates in the $(g,h,u)$ space
a \emph{non-generic critical surface} $\mathcal{N}$ for those values of the parameters for which $(\hat{g},\hat{h})$
lies on the non-generic dense critical line of the original loop model at $u=0$, and a \emph{generic critical surface} $\mathcal{G}$
if $(\hat{g},\hat{h})$ lies on the generic critical line. The critical exponents along $\mathcal{N}$ and  $\mathcal{G}$ 
are those of the non-generic and generic critical lines at $u=0$, respectively.
The two surfaces meet along a \emph{dilute critical line} $\mathcal{N}\cap\mathcal{G}$ if $(\hat{g},\hat{h})=(g^*,h^*)$,
as given by \eqref{eq:ghstar}. 

\bigskip
A second source of criticality is when the mapping $a\mapsto u$ stops being invertible 
(\emph{i.e.}, $\partial u/\partial a\vert_{g,h}= 0$, where the derivative is taken \emph{at fixed $g$ and $h$}) 
while the point $(\hat{g},\hat{h})=(g/a^2,h/a)$ is still subcritical. This
latter type of criticality is typical of stuffed maps and describes a transition to a tree-like structure via a proliferation 
of blocks. 
Upon writing, as in \eqref{eq:ua},
\begin{equation}
u=\frac{a(1-a)}{\hat{F}_1\left(\frac{g}{a^2},\frac{h}{a}\right)},
\label{eq:atou}
\end{equation}
and differentiating $u$ with respect to $a$ at fixed $g$ and $h$,  we can solve the
latter criticality condition $\partial u/\partial a\vert_{g,h}= 0$ as 
\begin{equation}
a=\frac{\hat{F}_1(\hat{g},\hat{h})+\hat{D}_1(\hat{g},\hat{h})}{2\hat{F}_1(\hat{g},\hat{h})+\hat{D}_1(\hat{g},\hat{h})},
\quad \hat{D}_1(\hat{g},\hat{h}):=\left(2\hat{g}\frac{\partial}{\partial\hat{g}}
+\hat{h}\frac{\partial}{\partial\hat{h}}\right)\hat{F}_1(\hat{g},\hat{h}),
\label{eq:duda0a}
\end{equation}
and, accordingly
\begin{equation}
u=\frac{\hat{F}_1(\hat{g},\hat{h})+\hat{D}_1(\hat{g},\hat{h})}{(2\hat{F}_1(\hat{g},\hat{h})+\hat{D}_1(\hat{g},\hat{h}))^2}.
\label{eq:duda0u}
\end{equation}
This equation defines a \emph{tree critical surface} $\mathcal{T}$ with exponents characteristic of tree-like configurations.
We will refer to the critical line $\mathcal{T}\cap \mathcal{N}$ (respectively $\mathcal{T}\cap \mathcal{G}$) as the
\emph{dual non-generic critical line} (respectively the \emph{dual generic critical line}). Indeed, as explained in \cite{DG25},
the exponents along these lines are linked by Liouville quantum duality relations to those on $\mathcal{N }$ and $\mathcal{G}$ 
respectively. Finally, a triple point $\mathcal{T}\cap \mathcal{G} \cap\mathcal{N}$ will be found, with 
exponents dual to those along the dilute critical line. 

The goal of this paper is to analyze in detail the different critical regimes described above and to give a complete
phase diagram of the system.

\section{Stuffed quadrangulations without loops}
\label{sec:stuffedquads}
Let us start by analyzing the model of stuffed quadrangulations without loops, \emph{i.e.}, our model at $h=0$.
As explained in \cite{DG26}, this model is, by standard duality of maps, fully equivalent to the model of
tetravalent maps with touching points introduced in \cite{1990MPLA....5.1041D}. Even though derived via a different,
combinatorial treatment, the results presented here are identical to those given in this latter reference. 

For $h=0$, \eqref{eq:Rhat} simplifies into
\begin{equation}
\hat{R}(v)=   v + 3\hat{g}\, \hat{R}(v)^2, \quad \hat{F}_1= 2 \int_0^1\hat{R} (v)dv.
\label{eq:Rquadeq}
\end{equation}
We deduce that $\hat{R}_1=1+3 \hat{g} \hat{R}_1^2$ where $\hat{R}_1:=\hat{R}(1)$, namely
\begin{equation}
\hat{R}_1=\frac{1-\sqrt{1-12\hat{g}}}{6\hat{g}}, 
\label{eq:Rquadsol}
\end{equation}
where we recognize the critical point at $\hat{g}=1/12$ of pure quadrangulations, at which $\hat{R}_1=2$.
We also obtain, by a change of variable $v\to \tilde{R}=\hat{R}(v)$, that
\begin{equation}
\hat{F}_1= 2 \int_0^{\hat{R}_1}\tilde{R} (1-6 \hat{g} \tilde{R})d\tilde{R}=\hat{R}_1^2-4 \hat{g}\hat{R}_1^3=\frac{1}{3}\hat{R}_1
(4-\hat{R}_1),
\label{eq:F1val}
\end{equation}
and $d\hat{R}_1/d\hat{g}=3\hat{R}_1^3/(2-\hat{R}_1)$, so that
\begin{equation}
\frac{d \hat{F}_1}{d\hat{g}}=2 \hat{R}_1^3.
\label{eq:dF1dg}
\end{equation}
We immediately deduce that, for $\hat{g}\to 1/12$, $\hat{R}_1$ has a singularity $\propto(1/12-\hat{g})^{1/2}$,
while $\hat{F}_1$ has a singularity $\propto(1/12-\hat{g})^{3/2}$ ($\gamma_{\text{str}}=-1/2$).
In terms of the variables $(\hat{R}_1,a)$, the parametrization \eqref{eq:ua} then reads
\begin{equation}
g = \frac{(\hat{R}_1-1)a^2}{3\hat{R}_1^2},\quad u = \frac{3a(1-a)}{\hat{R}_1(4-\hat{R}_1)}, \quad
F_1(g,u)= \frac{1}{3a}\hat{R}_1(4-\hat{R}_1).
\label{eq:Raparam}
\end{equation}

\paragraph{Pure gravity critical line.} This line is characterized by $g/a^2 =\hat{g}=1/12$, \emph{i.e.}, $\hat{R}_1=2$ (thus 
$\hat{F}_1=4/3$), so that $a=\sqrt{12g}$ and 
\begin{equation}
u = u(g) = \frac{3}{4}\sqrt{12g}\,\big(1-\sqrt{12g}\big),\qquad \frac{3}{64}\le g\le\frac{1}{12}.
\label{eq:uofg}
\end{equation}
From \eqref{eq:atou}, we have $\partial u/\partial a\vert_{g} \propto \hat{F}_1^{-2}((1-2a)\hat{F}_1 + 2(1-a)\hat{g}\, d\hat{F}_1/d\hat{g})\propto (3-4a)$ at $\hat{g}=1/12$: 
the pure gravity critical line is therefore reached only for $a\ge3/4$, hence the lower bound in \eqref{eq:uofg}. 
When approaching the pure gravity line at fixed $g>3/64$, $F_1$ has a singularity $\propto(u(g)-u)^{3/2}$ in $u$ 
(see Appendix~\ref{app:A}), corresponding to a string 
susceptibility exponent $\gamma_{\text{str}}=-1/2$.
\paragraph{Tree critical line.}
For fixed $g<3/64$, the parameter $u=u(a)$ given by \eqref{eq:atou} reaches its maximum at $a=\frac{\hat{F}_1+\hat{D}_1}{2\hat{F}_1+\hat{D}_1}$ (see \eqref{eq:duda0a}), with
$\hat{D}_1=2\hat{g}\frac{d \hat{F}_1}{d\hat{g}}$, namely
$a= \frac{3\hat{R}_1}{2(\hat{R}_1+2)}$, before $\hat{g}$ reaches $1/12$.
For this value of $a$, we have 
\begin{equation}
g = \frac{3(\hat{R}_1-1)}{4(\hat{R}_1+2)^2},\ \ u = \frac{9}{4(\hat{R}_1+2)^2}
\quad\Longleftrightarrow\quad
g = g(u)=\frac{1}{2}\sqrt{u}(1-2\sqrt{u}),\ \ \frac{9}{64}\le u\le\frac{1}{4}.
\label{eq:gofu}
\end{equation}
Note that this tree critical line starts at the point $(g,u)=(0,1/4)$, which describes critical trees made of annuli only.
When approaching this line for $u>9/64$, $F_1$
has a singularity $\propto(g(u)-g)^{1/2}$ in $g$ (see Appendix~\ref{app:A}), corresponding to a string 
susceptibility exponent $\gamma_{\text{str}}=1/2$.

\begin{figure}[h]
  \centering
  \fig{.6}{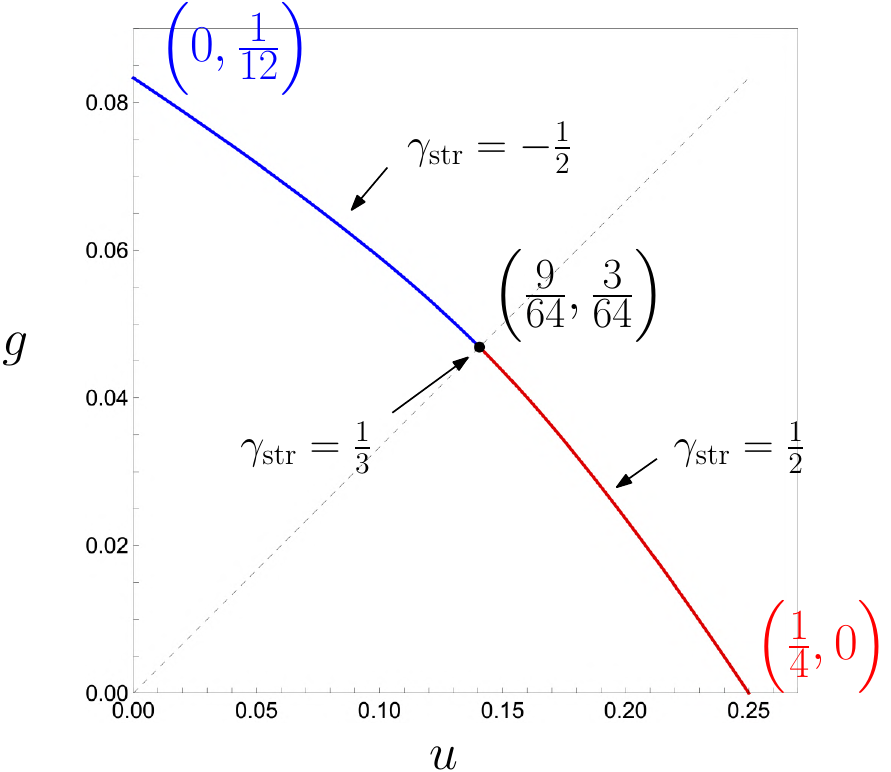}
   \caption{The critical lines in the $(u,g)$ plane for stuffed quadrangulations. The pure gravity critical line \eqref{eq:uofg}
   in blue meets the tree critical line \eqref{eq:gofu} in red at the dual critical point $(u,g)=(9/64,3/64)$. The 
   figure is symmetric under $u\leftrightarrow 3g$.}
    \label{fig:diagh0}
\end{figure}

\paragraph{Dual critical point.} The two critical lines meet at the dual critical point \cite{1990MPLA....5.1041D}
\begin{equation}
g=\frac{3}{64},\quad u=\frac{9}{64},
\label{eq:triplep}
\end{equation} 
with a continuous
slope ($dg/du=-1/3$ on both sides -- see \eqref{eq:uofg} and \eqref{eq:gofu}). 
At this point, we have both $\partial u/\partial a\vert_{g}= 0$ 
and $\hat{g}=1/12$. When approaching it 
at fixed $g=3/64$, $F_1$ has a singularity $\propto(9/64-u)^{2/3}$ (see Appendix~\ref{app:A}), corresponding to a string 
susceptibility exponent $\gamma_{\text{str}}=1/3$.
We recognize here the Liouville quantum duality relation \cite{1995PhRvD..51.1836K}
\begin{equation}
\gamma_{\text{str}} = \frac{1}{3} = \frac{\gamma}{\gamma-1}\Big|_{\gamma=-1/2}
\end{equation}
relating the string susceptibility exponent at the dual point to that along the pure gravity critical line.
 Figure~\ref{fig:diagh0} displays the critical lines in the $(u,g)$ plane.

\bigskip
\begin{rem}\label{rem:sym}  Note that the diagram is symmetric under the exchange
\begin{equation}
u\leftrightarrow 3g.
\end{equation}
This may be seen by noting that $R_1 := R(v{=}1)$ obeys the algebraic equation, symmetric in $u\leftrightarrow 3g=w$,
\begin{equation}
R_1= 1 + (u+w)\,R_1^2 - \frac{uw}{3}\,R_1^4 .
\label{eq:Rsym}
\end{equation}
Indeed we have, by \eqref{eq:Rvughn} and \eqref{eq:F1val}, 
\begin{equation}
\begin{split}
& R_1=1+u F_1R_1+3g R_1^2, \\
& F_1=\frac{1}{a}\hat{F}_1=\frac{1}{a}(\hat{R}_1-\hat{g}\hat{R}_1^3)=R_1-gR_1^3,\\
\end{split}
\label{eq:R1F1sym}
\end{equation}
which, upon eliminating $F_1$, 
yields $R_1=1+(u+3g)R_1^2 -ugR_1^4$, hence \eqref{eq:Rsym}. In particular, $R_1$ has the same square-root 
singularity when approaching the two critical lines \eqref{eq:uofg} and \eqref{eq:gofu}.
Note however that $F_1=R_1-g R_1^3$ is not symmetric under the exchange $u\leftrightarrow 3g$, and has a different 
singularity exponent $1-\gamma_{\text{str}}=3/2$ and  $1-\gamma_{\text{str}}=1/2$ on the two critical lines.
\end{rem}

Many other exact results may be obtained for planar stuffed quadrangulations by combinatorial and analytic tools.
We give in Appendix~\ref{app:B} three such results concerning stuffed quadrangulations with a \emph{fixed
total number $N$ of cells} (quadrangles and annuli) and a weight $x$ per annulus, as obtained by setting $u=g\, x$ 
in the various generating functions of interest, and extracting the coefficient $g^N$ of their expansion in $g$.
Note that the dual critical point, which lies on the line $u= 3 g$, corresponds in the variable $x$ to a transition at $x=3$.  
\begin{figure}[h]
  \centering
  \fig{.6}{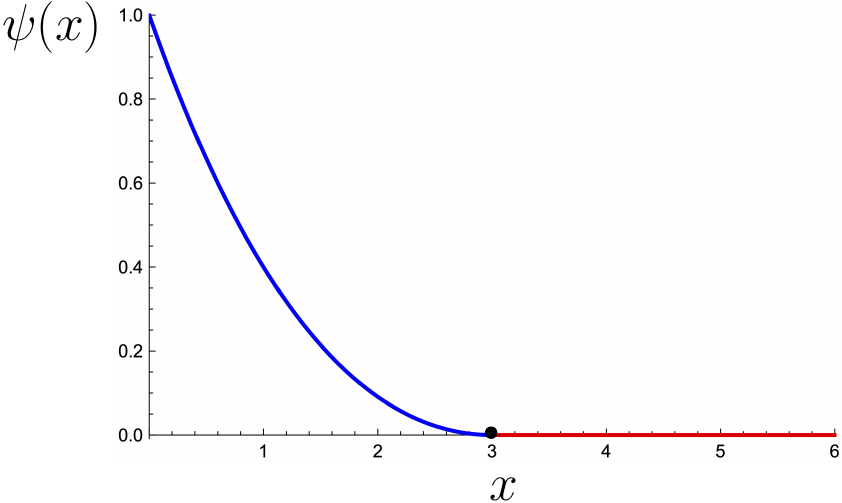}
   \caption{The order parameter $\psi(x)$, defined as the density of quadrangular cells in the root block in 
   rooted stuffed quadrangulations made of a large total number $N$ of cells, with a weight $x$ per cylindrical cell.}
    \label{fig:OrderParam}
\end{figure}
We first present a fully explicit expression of  the \emph{canonical} partition function $M_N(x):=
[g^N]F_1(g,g\, x)$ as a sum over a single integer parameter -- see \eqref{eq:MNbis}. We then 
derive the large $N$ \emph{average density $\varphi(x)$ of cylindrical cells}:
\begin{equation}
\varphi(x)=\frac{2x}{9+x} \ \ \hbox{for}\ 0\leq x\leq 3, \qquad
\varphi(x)=\frac{x-1}{1+x}\ \ \  \hbox{for}\  x\geq 3.
\end{equation}
In particular $\varphi(3)=1/2$, \emph{i.e.}, half of the cells are annuli at the transition point.
We finally compute the average size (number of quadrangles) of the root block, which behaves as 
$N \psi(x)+o(N)$ for large $N$, with
\begin{equation}
\psi(x)=\frac{(3-x)^2}{9+x} \ \ \hbox{for}\ 0\leq x\leq 3, \qquad
\psi(x)=0\ \ \  \hbox{for}\  x\geq 3.
\end{equation}
This quantity, which we display in Figure~\ref{fig:OrderParam}, is therefore a good \emph{order parameter} of the (continuous) transition at $x=3$.

\section{Stuffed quadrangulations with loops: the $\boldsymbol{n=0}$ case}
\label{sec:stuffedquadswloopsn0}
Assuming now that $h\geq 0$, we can combine the results of the previous sections to obtain straightforwardly
the phase diagram in the $(u,g,h)$ space of the rigid loop model in the limit $n\to 0$.
As explained in \cite{BBG12}, this limit actually describes configurations of (stuffed) quadrangulations 
equipped with a fixed finite number of rigid loops. 

Taking $n\to 0$ in \eqref{eq:Rhat}, we
find that $\hat{R}_1$ is given by \eqref{eq:Rquadsol}, solution of  $\hat{R}_1=1+3 \hat{g} \hat{R}_1^2$,
irrespectively of $\hat{h}$. This agrees with the statement of Remark~\ref{rem:n0} that the generic critical line
at $u=0$ is the vertical segment $\hat{g}=1/12$, $0\leq \hat{h} \leq 1/8$. The parametrization
\eqref{eq:Raparam}, independent of $h$, is therefore valid in the limit $n\to 0$, completed by the relation $h=a \hat{h}$
as in \eqref{eq:ua}.

\begin{figure}[h]
  \centering
  \fig{.6}{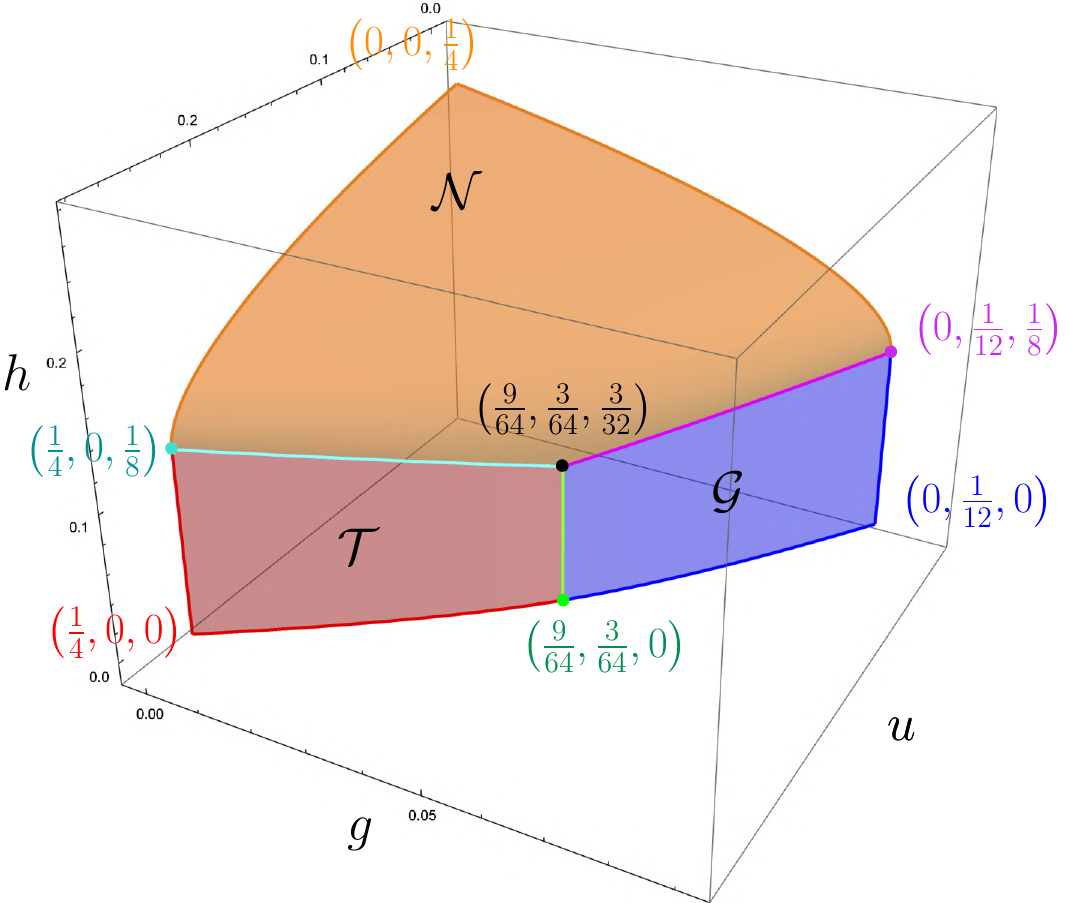}
   \caption{The critical surfaces in the $(u,g,h)$ space for stuffed quadrangulations with loops in the limit $n\to0$. 
   The non-generic (dense) critical surface $\mathcal{N}$ (orange), the pure gravity critical surface $\mathcal{G}$ (blue) 
   and the tree critical surface $\mathcal{T}$ (red), as well as the dual non-generic critical line $\mathcal{N}\cap\mathcal{T}$ 
   (cyan), the dilute critical line $\mathcal{N}\cap\mathcal{G}$ (magenta) and the dual generic critical line
    $\mathcal{G}\cap\mathcal{T}$ (green).
   All meet at the triple point $(9/64,3/64,3/32)$.
   The figure is symmetric under the exchange $u\leftrightarrow 3g$.}
    \label{fig:diagramn0}
\end{figure}

\paragraph{The non-generic critical surface $\boldsymbol{\mathcal{N}}$.} It is characterized
by the non-generic criticality condition \eqref{eq:nongenhR1} $4\hat{h}\hat{R}_1=1$, and therefore $4h\hat{R}_1=a$. 
This, with \eqref{eq:Raparam}, leads to the following 
parametric equation for $\mathcal{N}$ in terms of the variables $(\hat{R}_1,a)$:
\begin{equation}
g = \frac{(\hat{R}_1-1)a^2}{3\hat{R}_1^2},\quad u = \frac{3a(1-a)}{\hat{R}_1(4-\hat{R}_1)}, \quad
h=\frac{a}{4\hat{R}_1}.
\label{eq:Raparamn0}
\end{equation}
Eliminating $a$ and $\hat{R}_1$, we end up with the explicit equation 
\begin{equation}
u=u_{\scriptscriptstyle{\mathcal{N}}}(g,h)=\frac{16 h^2 (3 g-4 h+16 h^2)}{g-16 h^2}.
\end{equation}
We do not give at this point the explicit range of the variables $g$ and $h$ as the frontier of the
domain $\mathcal{N}$ is best described by its intersection with the surfaces $\mathcal{G}$ and $\mathcal{T}$,
which we discuss now.

\paragraph{The generic critical surface $\boldsymbol{\mathcal{G}}$.} 
The generic critical surface $\mathcal{G}$ in the $(u,g,h)$ space, characterized by $\hat{g}=1/12$ (hence $a=\sqrt{12g}$)
and $0\leq \hat{h} \leq 1/8$,
is the vertical extension of the line \eqref{eq:uofg}, namely 
\begin{equation}
u = u_{\scriptscriptstyle{\mathcal{G}}}(g) = \frac{3}{4}\sqrt{12g}\,\big(1-\sqrt{12g}\big), \quad 0\leq h \leq h(g)=\frac{\sqrt{12g}}{8}.
\end{equation}
The height $h(g)$ varies from the value $1/8$ for $(u{=}0,g{=}1/12)$ down to value $3/32$ for $(u{=}9/64,g{=}3/64)$. 
The upper boundary of the surface $\mathcal{G}$, \emph{i.e.}, 
\begin{equation}
u=u_{\scriptscriptstyle{\mathcal{G}}}(g),\quad h=h(g), \quad \frac{3}{64}\leq g\leq \frac{1}{12},
\end{equation}
is nothing but the dilute critical line $\mathcal{N}\cap\mathcal{G}$, as can be cross-checked by noting that
$u_{\scriptscriptstyle{\mathcal{G}}}(g)=u_{\scriptscriptstyle{\mathcal{N}}}(g,h(g))$.

\paragraph{The tree critical surface $\boldsymbol{\mathcal{T}}$.} 
The tree critical surface $\mathcal{T}$ is the vertical extension of the line \eqref{eq:gofu}, namely 
\begin{equation}
g = g_{\scriptscriptstyle{\mathcal{T}}}(u)=\frac{1}{2}\sqrt{u}(1-2\sqrt{u}), \quad 0\leq h \leq \bar{h}(u)=\frac{\sqrt{u}}{4}.
\end{equation} 
The height $\bar{h}(u)$ is obtained via $\bar{h}(u)=\frac{a}{4\hat{R}_1}$ where $a= \frac{3\hat{R}_1}{2(\hat{R}_1+2)}$,
namely $\bar{h}(u)=\frac{3}{8(\hat{R}_1+2)}$, while $u = \frac{9}{4(\hat{R}_1+2)^2}$, see \eqref{eq:gofu}. This height 
varies from the value $1/8$ for $(u{=}1/4,g{=}0)$ down to the value $3/32$ for $(u{=}9/64,g{=}3/64)$. 
The upper boundary of the surface $\mathcal{T}$, \emph{i.e.}, 
\begin{equation}
g=g_{\scriptscriptstyle{\mathcal{T}}}(u),\quad h=\bar{h}(u), \quad \frac{9}{64}\leq u\leq \frac{1}{4},
\end{equation}
is nothing but the dual non-generic critical line $\mathcal{N}\cap\mathcal{T}$, as can be cross-checked by noting that
$u=u_{\scriptscriptstyle{\mathcal{N}}}(g_{\scriptscriptstyle{\mathcal{T}}}(u),\bar{h}(u))$.
The vertical intersection $\mathcal{G}\cap\mathcal{T}$ is what we call the dual generic critical line, with 
equation $u=9/64$, $g=3/64$, $0\leq h\leq 3/32$.

\paragraph{The triple point.} 
The critical surfaces $\mathcal{N}$, $\mathcal{G}$ and $\mathcal{T}$ meet at the triple point
\begin{equation}
u=\frac{9}{64}, \quad g=\frac{3}{64}, \quad h=\frac{3}{32}.
\end{equation}

The $n\to 0$ phase diagram in the $(u,g,h)$ space is plotted in Figure~\ref{fig:diagramn0}.
It is symmetric under the exchange $u\leftrightarrow 3g$.
   
 \section{Stuffed quadrangulations with loops: arbitrary $\boldsymbol{n}$}
\label{sec:stuffedquadswloops}

\subsection{The non-generic critical surface $\boldsymbol{\mathcal{N}}$}
\label{sec:surfaceN}
We can easily obtain an explicit parametrization for all $n$, $0\le n\leq2$, of 
the non-generic critical surface $\mathcal{N}$. Indeed, this surface corresponds to values of $g$, $h$ and $a$
such that the point $(\hat{g}{=}g/a^2,\hat{h}{=}h/a)$ lies on the parabola \eqref{eq:nongenline} of Section~\ref{sec:generalities}
\begin{equation}
\hat{g}=\frac{3}{2+b^2}\left(\hat{h}-\frac{2-n}{2b^2}\hat{h}^2\right),
\label{eq:nongenlinehat}
\end{equation}
with $\hat{g}< g^*$, as given by \eqref{eq:ghstar} -- see Figure~\ref{fig:diagu0n1}. This parabola is the location where the non-generic 
criticality condition $4\hat{h}\hat{R}_1=1$ is satisfied, a condition which, since 
 $R_1=\hat{R}_1/a$ and $h=\hat{h}a$, can be reformulated as
\begin{equation}
4h\, R_1=1.
\label{eq:nongencrit}
\end{equation}
Equation~\eqref{eq:nongenlinehat} fixes the value of $a$ via the following proposition:
\begin{prop}
Under the substitution $\hat{g} = g/a^2$, $\hat{h} = h/a$:
\begin{itemize}
\item[-] the non-generic critical condition \eqref{eq:nongenlinehat} can be reformulated as:
\begin{equation}
a = a_{\scriptscriptstyle{\mathcal{N}}}(g,h)= \frac{2b^2(2+b^2) g+3(2-n) h^2}{6b^2\,h};
\label{eq:nongena}
\end{equation}
\item[-] the condition $\hat{g}< g^*$ becomes:
\begin{equation}
g<\eta\,h^2, \quad \eta = \frac{3(2-n)}{2b^2(2-b)^2} = \frac{g^*}{(h^*)^2},
\label{eq:kappaval}
\end{equation}
independently of $u$.
\end{itemize}
\end{prop}

\begin{figure}[h]
  \centering
  \fig{.6}{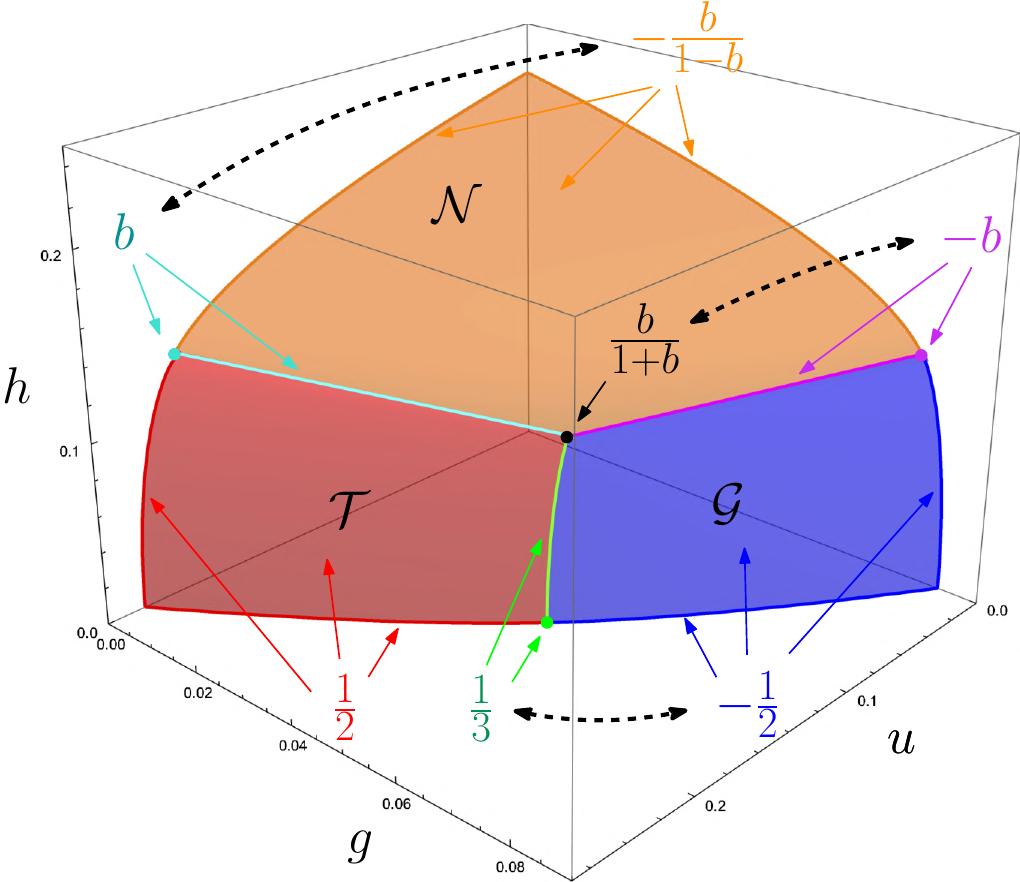}
   \caption{The critical surfaces in the $(u,g,h)$ space for stuffed quadrangulations with loops -- here at $n=1$. 
   The non-generic (dense) critical surface $\mathcal{N}$ (orange), the pure gravity critical surface $\mathcal{G}$ (blue) 
   and the tree critical surface $\mathcal{T}$ (red), as well as the dual non-generic critical line $\mathcal{N}\cap\mathcal{T}$ 
   (cyan), the dilute critical line $\mathcal{N}\cap\mathcal{G}$ (magenta) and the dual generic critical line
    $\mathcal{G}\cap\mathcal{T}$ (green).
   All meet at the triple point (black). We indicated with the corresponding color the value of the string susceptibility exponent 
   $\gamma_{\text{str}}$ in terms of $b=\frac{1}{\pi}\arccos\left(\frac{n}{2}\right)$. The dashed lines indicate exponents related by the Liouville quantum duality relation
   $\gamma_{\text{str}} \leftrightarrow \gamma_{\text{str}}'= \frac{\gamma_{\text{str}}}{\gamma_{\text{str}}-1}$.}
    \label{fig:diagramn1}
\end{figure}

\bigskip
Using now the explicit expression of Section~\ref{sec:generalities}: 
\begin{equation}
\hat{F}_1=\frac{8(2-n)(1-b^2)^2\hat{h}-C_b}{3(2+b^2)(4-n^2)\hat{h}^2},
\label{eq:explicitF1hat}
\end{equation}
with $C_b$ as in \eqref{eq:explicitF1}, we may rewrite the parametrization $u=a(1-a)/\hat{F}_1$ with 
$a=a_{\scriptscriptstyle{\mathcal{N}}}(g,h)$ and $\hat{h}=h/a_{\scriptscriptstyle{\mathcal{N}}}(g,h)$ to get the following
equation for the non-generic critical surface:
\begin{prop}
\label{prop:Nsurf}
The non-generic critical surface $\mathcal{N}$ (see Figure~\ref{fig:diagramn1}) is characterized by
\begin{equation}
u=u_{\scriptscriptstyle{\mathcal{N}}}(g,h) = \frac{3(4-n^2)\,h^2\,\big[\,6b^2h - 3(2-n)h^2 - 2b^2(2+b^2)\,g\,\big]}{9(2-n)K_b\,h^2 - 2b^2C_b\,g},
\quad K_b = 4b^4-8b^2+2-n,
\label{eq:usurf}
\end{equation}
and  $C_b$ as in \eqref{eq:explicitF1}.
\end{prop}
We leave the discussion of the range of variation of $g$ and $h$ to our study of the frontiers
$\mathcal{N}\cap\mathcal{G}$ and $\mathcal{N}\cap\mathcal{T}$ below.

\bigskip
\begin{rem}[Symmetry $u\leftrightarrow c(n)\,g$]
Let us set $w = c(n)\,g$ with
\begin{equation}
c(n) = \frac{2b^2(2+b^2)(2+n)}{3K_b}.
\end{equation}
The parametrization \eqref{eq:usurf} of $\mathcal{N}$ can be written in the following form, manifestly symmetric 
under $u\leftrightarrow w$:
\begin{equation}
u + w - \frac{C_b}{3(4-n^2)(2+b^2)\,h^2}\,uw = \frac{(2+n)\,\big(2b^2h-(2-n)h^2\big)}{K_b},
\label{eq:symhu}
\end{equation}
\emph{i.e.}, for fixed $h$, an arc of hyperbola $(u-\Upsilon)(w-\Upsilon)={\text{const}}$, with $\Upsilon = 3(4-n^2)(2+b^2)h^2/C_b$.
We have no direct explanation for this symmetry. From \eqref{eq:symhu}, we see that $h$, and therefore $R_1=1/(4h)$ are both 
symmetric under $u\leftrightarrow w$.  As for $F_1=\hat{F}_1/a$ however, it may be expressed in terms of $R_1$ 
and $g$ as  
\begin{equation}
F_1=\frac{2 K_b}{b^2 (n+2)}R_1-\frac{64 C_b }{9 \left(4-n^2\right)}g\, R_1^3,
\end{equation}
which is \emph{not} symmetric under $u\leftrightarrow w$.
\end{rem}

\paragraph{The dilute critical line.} The dilute critical line $\mathcal{N}\cap\mathcal{G}$ corresponds to 
$(\hat{g},\hat{h})=(g^*,h^*)$ with, from \eqref{eq:explicitF1hat} at $\hat{h}=h^*$, 
\begin{equation}
\begin{split}
&\hat{F}_1=F_1^*:=\frac{(2-n)(b^2-2b+3)\,Q_b}{3\,b^4(2-b)^4(2+n)}, \\ &
Q_b = 4b^6 - 24b^5 + 28b^4 + 48b^3 - 74b^2 - 12b + 18 - 3n\,(b^2-2b+3).\\
\label{eq:Qb}
\end{split}
\end{equation} 
Writing $(g,h,u)=(a^2 g^*,\ a h^*,\ a(1-a)/F_1^*)$, we obtain, upon eliminating $a$ the following parametrization
of the dilute critical line 
\begin{equation}
g = g_{\scriptscriptstyle{\mathcal{N}\cap\mathcal{G}}}(h)=\eta\,h^2, \quad u = u_{\scriptscriptstyle{\mathcal{N}\cap\mathcal{G}}}(h)
=\frac{3(4-n^2)(b^2-2b+3)}{Q_b}h\,(h^* - h)
\label{eq:dilute}
\end{equation}
with $\eta$ and $h^*$  as in \eqref{eq:kappaval} and \eqref{eq:ghstar}.
\begin{rem}
Note that the constants $C_b$ in \eqref{eq:explicitF1}, $K_b$ in \eqref{eq:usurf} and $Q_b$ in \eqref{eq:Qb} all
vanish as $b^2\propto 2-n$ so that all physical quantities in Section~\ref{sec:surfaceN} have a finite 
and non-vanishing limit when $n\to 2$. 
\end{rem}

\subsection{The generic critical surface $\boldsymbol{\mathcal{G}}$ at first order in $\boldsymbol{n}$}
\label{sec:surfaceG}
Even though a parametric representation in terms of elliptic functions is given
in \cite{BBG12} for rigid loops on planar quadrangulations ($u=0$), it is rather involved 
and not easily extended to describe the case of arbitrary $u$.
Here we prefer to examine the deformation for small $n$ of the critical surfaces $\mathcal{G}$ and $\mathcal{T}$ 
from their simple forms of Section~\ref{sec:stuffedquadswloopsn0} at $n=0$.
More precisely, we will provide explicit expressions for the location of these surfaces at first order in $n$.

We start by discussing the location of the generic critical line at $u=0$ ($a=1$, $g=\hat{g}$, $h=\hat{h}$) at first order in $n$.
This line is characterized by $f(1)=0$ with $f$ solution of \eqref{eq:eqforf} with
$\rho=6\hat{g} \hat{R}_1$, and  $\tau=4\hat{h}\hat{R}_1$. For small $n$, the condition $f(1)=0$ implies that 
$\rho=1+\mathcal{O}(n)$, and more precisely that
\begin{equation}
\rho=1-\frac{n}{2}\int_0^1 dy (1-y) \tau^2 y \sum_{k\geq 1} k\, w_k (\tau^2y)^{k-1}+ \mathcal{O}(n^2),
\end{equation}
namely
\def\SS{S}
\begin{equation}
\begin{split}
&\rho=\rho_c(\tau)=1 - \frac{n}{2}\,\SS(\tau) + \mathcal{O}(n^2),\\
&\hbox{with}\ \SS(\tau) = \sum_{k\ge1}\frac{k\,w_k\,\tau^{2k}}{(k+1)(k+2)} 
=\frac{1}{24} \tau^2 \, _2F_1\left(\frac{3}{2},\frac{3}{2};4;\tau^2\right).\\
\end{split}
\end{equation}
Using, for $\rho=\rho_c(\tau)$, 
\begin{equation}
f(x)=1-x+\frac{n}{2} \sum_{k\geq 1} \frac{k\,w_k\,\tau^{2k}}{(k+1)(k+2)}(x-x^{k-1})+ \mathcal{O}(n^2),
\end{equation}
we obtain 
\begin{equation}
\begin{split}
I_0&:=\int_0^1f(x)dx=\frac{1}{2}+\frac{n}{4} \left(\SS(\tau)-2S_1(\tau)\right)+ \mathcal{O}(n^2),\\
I_1&:=\int_0^1x f(x)dx=\frac{1}{6}+\frac{n}{6} \left(\SS(\tau)-2S_1(\tau)+
S_2(\tau)\right)+ \mathcal{O}(n^2),\\
\end{split}
\end{equation}
with
\begin{equation}
\begin{split}
S_1(\tau) & = \sum_{k\ge1}\frac{w_k\,\tau^{2k}}{(k+1)(k+2)}= \frac{1}{2}\, _2F_1\left(\frac{1}{2},\frac{1}{2};3;\tau^2\right)-\frac{1}{2},\\
S_2(\tau) &= \sum_{k\ge1}\frac{(2-k)\,w_k\,\tau^{2k}}{(k+1)^2(k+2)}\\
&=-\frac{4}{\tau^2}\left(\, _2F_1\left(-\frac{1}{2},-\frac{1}{2};1;\tau^2\right)\!-\!4 \,
   _2F_1\left(-\frac{1}{2},-\frac{1}{2};2;\tau^2\right)\!+\!3\right)-1.\\
\end{split}
\label{eq:s1s2}
\end{equation}
Plugging these expansions in $\hat g = \rho I_0/6$, $\hat h = \tau I_0/4$ and $\hat F_1 = 2I_1/I_0^2$
(as obtained from \eqref{eq:reduced} and \eqref{eq:fromf} with $g$, $h$, $R_1$ and $F_1$ replaced by
$\hat{g}$, $\hat{h}$, $\hat{R}_1$ and $\hat{F}_1$), we get:

\begin{prop}
In terms of the parameter $\tau\in [0,1]$, the generic critical line at $u=0$ (see Figure~\ref{fig:diagu0n1}) is characterized, at first order in $n$, by
$(g,h,u)=(\hat{g},\hat{h},0)$ with
\begin{equation}
\hat{g} = \frac{1}{12}\big(1 - n\,S_1(\tau)\big)+  \mathcal{O}(n^2), \quad
\hat{h} = \frac{\tau}{8}\Big(1 + \frac n2\SS(\tau) - n\,S_1(\tau)\Big)+ \mathcal{O}(n^2).
\label{eq:genline}
\end{equation}
The value of $\hat F_1$ along this line is: 
\begin{equation}
\hat{F}_1 = \frac{4}{3}\big(1 + n\,S_2(\tau)\big)+ \mathcal{O}(n^2).\\
\label{eq:genline2}
\end{equation}
\end{prop}
Note that the involved sums are convergent up to $\tau=1$ (corresponding to the dilute critical point $(g^*,h^*)$), with $S_1(1) = \frac{16}{9\pi}-\frac{1}{2}$,
 $\SS(1) = \frac{4}{9\pi}$ and $S_2(1) = \frac{368}{9\pi}-13$.

\bigskip
We may now use \eqref{eq:genline} and \eqref{eq:genline2} to get, from $(g,h,u)=
(a^2\hat{g}, a\, \hat{h}, a(1-a)/\hat{F}_1)$, the parametrization of the generic critical surface $\mathcal{G}$. In terms of the variables
$\tau$ and $a$, namely
\begin{equation}
\begin{split}
&g = \frac{a^2}{12}\big(1 - nS_1(\tau)\big)+ \mathcal{O}(n^2), \quad
h = \frac{a\tau}{8}\Big(1 + \frac n2\SS(\tau) - nS_1(\tau)\Big)+ \mathcal{O}(n^2), \\
&u = \frac{3}{4}\,a(1-a)\,\big(1 - nS_2(\tau)\big)+ \mathcal{O}(n^2). \\
\end{split}
\end{equation}
Solving the first two equations at first order in $n$ as $a=\sqrt{12g}(1+\frac{n}{2}S_1(\tau_0))+ \mathcal{O}(n^2)$, 
$\tau=\tau_0(1+\frac{n}{2}(S_1(\tau_0)-\SS(\tau_0)))+ \mathcal{O}(n^2)$ with $\tau_0:=\frac{4h}{\sqrt{3g}}$, 
we obtain, passing from the parameters $(a,\tau)$ to the physical weights $(g, h)$, the equivalent expression for $\mathcal{G}$:
\begin{prop}
The generic critical surface $\mathcal{G}$ (see Figure~\ref{fig:diagramn1}) may be characterized, at first order in $n$, by
\begin{equation}
\begin{split}
u=u_{\scriptscriptstyle{\mathcal{G}}}(g,h) &= \frac{3}{4} \sqrt{12g}(1-\sqrt{12g}) \\
&\ \ + \frac{3n}{8}\,\sqrt{12g}\left((1\!-\!2\sqrt{12g})\,S_1\!\left(\frac{4h}{\sqrt{3g}}\right) 
\!-\! 2(1\!-\!\sqrt{12g})\,S_2\!\left(\frac{4h}{\sqrt{3g}}\right)\right)\\ & \ \  + \mathcal{O}(n^2).\\
\end{split}
\label{eq:uGgh}
\end{equation}
\label{prop:Gsurf}
\end{prop}

\bigskip
This surface connects the pure gravity critical line $u=u(g)$ of \eqref{eq:uofg} at $h=0$ to the exact dilute critical line 
$\mathcal{N}\cap\mathcal{G}$ \eqref{eq:dilute}
for $\tau=1$. Indeed,  setting $\tau=1$ fixes 
\begin{equation}
\tau_0=1-\frac{n}{2}\left(S_1(1)-\SS(1)\right)
+ \mathcal{O}(n^2)=1-\frac{n}{2}\left(\frac{4}{3\pi}-\frac{1}{2}\right)+ \mathcal{O}(n^2),
\end{equation}
which is equivalent to the relation $g=\eta h^2$ in \eqref{eq:dilute}, or equivalently $\tau_0=\frac{4h}{\sqrt{3g}}=
\frac{4}{\sqrt{3\eta}}$, by expanding $\eta$ in \eqref{eq:kappaval} at first order in $n$.
As for the relation \eqref{eq:uGgh}, it becomes for $\tau=1$ (hence $\tau_0=1+\mathcal{O}(n)$):
\begin{equation}
u= \frac{3}{4} \sqrt{12g}(1-\sqrt{12g}) + \frac{3n}{8}\,\sqrt{12g}\left(\frac{51}{2}-\frac{80}{\pi} 
\!-\! \sqrt{12g}\,\left( 25-\frac{704}{9\pi}\right)\right) + \mathcal{O}(n^2),
\end{equation}
which is precisely the first order expansion in $n$ of $u=u_{\scriptscriptstyle{\mathcal{N}\cap\mathcal{G}}}(h)$ in 
\eqref{eq:dilute} for $h=\sqrt{g/\eta}$.

\subsection{The tree critical surface $\boldsymbol{\mathcal{T}}$ at first order in $\boldsymbol{n}$}
\label{sec:surfaceT}
The location of the  tree critical surface $\mathcal{T}$ is obtained by solving the derivative condition (taken at fixed $g$ and $h$), $\partial u/\partial a\vert_{g,h}= 0$, which yields
for $a$ and $u$ the values given in \eqref{eq:duda0a} and \eqref{eq:duda0u} respectively. To be explicit, these values
require the knowledge of $\hat{F}_1$ for arbitrary $\hat{g}$ and $\hat{h}$. As in the previous section, we
can obtain an explicit expression for $\hat{F}_1$, hence a parametric representation of $\mathcal{T}$,
 at first order in $n$. From \eqref{eq:eqforf}, we deduce the expansion
\begin{equation}
f(x)=1-\rho x-\frac{n}{2} \sum_{k\geq 1} k\, w_k \tau^{2k}x^{k-1}\left(\frac{1}{k+1}-\frac{\rho}{k+2}\right)+ \mathcal{O}(n^2),
\end{equation}
hence
\begin{equation}
\begin{split}
I_0&:=\int_0^1f(x)dx=\left(1-\frac{\rho}{2}\right)-\frac{n}{2} \Sigma_0(\rho,\tau)+ \mathcal{O}(n^2),\\
I_1&:=\int_0^1x f(x)dx=\left(\frac{1}{2}-\frac{\rho}{3}\right)-\frac{n}{2} \Sigma_1(\rho,\tau)+\mathcal{O}(n^2),\\
\end{split}
\end{equation}
with
\begin{equation}
\begin{split}
&\Sigma_0(\rho,\tau) = \sum_{k\ge1}w_k\,\tau^{2k}\left(\frac{1}{k+1}-\frac{\rho}{k+2}\right),\\
&\Sigma_1(\rho,\tau) = \sum_{k\ge1}w_k\,\tau^{2k}\frac{k}{k+1}\left(\frac{1}{k+1}-\frac{\rho}{k+2}\right)
=\Sigma_0(\rho,\tau)-\Sigma(\rho,\tau),\\
\end{split}
\end{equation}
where
 \begin{equation}
\begin{split}
&\Sigma(\rho,\tau):=S_0(\tau)-\rho\, S_1(\tau),\\
& S_0(\tau) = \sum_{k\ge1}w_k\,\tau^{2k}\frac{1}{(k+1)^2}=
 \frac{4}{\tau^2}\left(\, _2F_1\left(-\frac{1}{2},-\frac{1}{2};1;\tau ^2\right)-1\right)-1,\\
&S_1(\tau) = \sum_{k\ge1}w_k\,\tau^{2k}\frac{1}{(k+1)(k+2)}= \frac{1}{2}\, _2F_1\left(\frac{1}{2},\frac{1}{2};3;\tau^2\right)-\frac{1}{2}\\
\end{split}
\label{eq:S0S1}
\end{equation}
as in \eqref{eq:s1s2}.
Plugging the expansions above in $\hat g = \rho I_0/6$, $\hat h = \tau I_0/4$ and $\hat F_1 = 2I_1/I_0^2$,
we obtain
\begin{equation}
\begin{split}
& \hat{F}_1(\hat{g},\hat{h}) =\frac{1-\frac{2\rho}{3}}{\left(1-\frac{\rho}{2}\right)^2} 
+ n\left( \frac{1}{\left(1-\frac{\rho}{2}\right)^2}\Sigma(\rho,\tau)-\frac{\rho}{6}
\frac{1}{\left(1-\frac{\rho}{2}\right)^3}\Sigma_0(\rho,\tau)\right)
+\mathcal{O}(n^2), \\
 &\hbox{with}\ \hat{g}= \frac{\rho}{6}\left(1-\frac{\rho}{2}\right) - n\,\frac{\rho\,\Sigma_0(\rho,\tau)}{12} + \mathcal{O}(n^2),\\
&\ \ \ \ \ \ \ \hat{h} =  \frac{\tau}{4}\left(1-\frac{\rho}{2}\right) - n\,\frac{\tau\,\Sigma_0(\rho,\tau)}{8}+\mathcal{O}(n^2).\\
\end{split}
\end{equation}
Alternatively, we may parametrize $\hat{g}$ and $\hat{h}$ by the values $\rho_\Qs$ and $\tau_\Qs$ corresponding
to the solution at $n=0$ (pure quadrangulations)
\begin{equation}
\hat{g}= \frac{\rho_\Qs}{6}\left(1-\frac{\rho_\Qs}{2}\right), \quad \hat{h} =  \frac{\tau_\Qs}{4}\left(1-\frac{\rho_\Qs}{2}\right), 
\end{equation}
in which case the above expansion for $\hat{F}_1$ simplifies into
\begin{equation}
\hat{F}_1(\hat{g},\hat{h}) =\frac{1-\frac{2\rho_\Qs}{3}}{\left(1-\frac{\rho_\Qs}{2}\right)^2} 
+ n\frac{1}{\left(1-\frac{\rho_\Qs}{2}\right)^2}\Sigma(\rho_\Qs,\tau_\Qs)
 +\mathcal{O}(n^2) .
\end{equation}
 Using
 \begin{equation}
 2\hat{g}\,\frac{\partial}{\partial \hat{g}} + \hat{h}\,\frac{\partial}{\partial \hat{h}}
= \frac{\rho_\Qs(2-\rho_\Qs)}{1-\rho_\Qs}\,\frac{\partial}{\partial \rho_\Qs}
+ \frac{\tau_\Qs}{1-\rho_\Qs}\,\frac{\partial}{\partial \tau_\Qs},
 \end{equation}
 we obtain, from \eqref{eq:duda0a},
 \begin{equation}
 \hat{D}_1(\hat{g},\hat{h})=\frac{\frac{2}{3}\rho_\Qs}{\left(1-\frac{\rho_\Qs}{2}\right)^2}+n
 \frac{\rho_\Qs(2-\rho_\Qs)\,\partial_{\rho_\Qs}\Sigma+ \tau_\Qs\,\partial_{\tau_\Qs}\Sigma
  + 2\rho_\Qs\,\Sigma}
       {(1-\rho_\Qs)\left(1-\frac{\rho_\Qs}{2}\right)^2}+\mathcal{O}(n^2),
\end{equation}
with $\Sigma=\Sigma(\rho_\Qs,\tau_\Qs)$, namely, using \eqref{eq:S0S1},
 \begin{equation}
\hat{D}_1(\hat{g},\hat{h})\!=\!\frac{\frac{2}{3}\rho_\Qs}{\left(1\!-\!\frac{\rho_\Qs}{2}\right)^2}+n
\frac{2\rho_\Qs S_0(\tau_\Qs)\!-\!\rho_\Qs(2\!+\!\rho_\Qs)S_1(\tau_\Qs)\!+\!\tau_\Qs (S_0'(\tau_\Qs)\!-\!\rho_\Qs S_1'(\tau_\Qs))}
{(1\!-\!\rho_\Qs)\left(1\!-\!\frac{\rho_\Qs}{2}\right)^2}+\mathcal{O}(n^2).
\end{equation}
Writing $g=a^2\hat{g}$ and $h=a\,\hat{h}$ with $a$ as in \eqref{eq:duda0a} and $u$ as in \eqref{eq:duda0u},
we obtain, using the short hand notations $S_0=S_0(\tau_\Qs)$ and
$S_1=S_1(\tau_\Qs)$, 
\begin{equation}
\begin{split}
&a=\frac{3}{2(3-\rho_\Qs)}\left(1\!+\!\frac{n}{2} A \right)\!+\!\mathcal{O}(n^2),\ \   A:=\frac{(2\!-\!\rho_\Qs) \rho_\Qs  (2 S_0\!-\!3 S_1)\!+\!(3\!-\!2 \rho_\Qs )  \tau_\Qs (S_0'\!-\!\rho_\Qs S_1')}{
   (3-\rho_\Qs) (1-\rho_\Qs)},\\
& g=\frac{3 (2-\rho_\Qs) \rho_\Qs }{16 (3-\rho_\Qs)^2}\left(1+n\, A \right)+\mathcal{O}(n^2),\quad
h= \frac{3 (2-\rho_\Qs) \tau_\Qs }{16 (3-\rho_\Qs)}
\left(1+\frac{n}{2}A \right)+\mathcal{O}(n^2),\\
&u=\frac{9 (2-\rho_\Qs)^2}{16 (3-\rho_\Qs)^2}\left(1-n\frac{
(3 - 2 \rho_\Qs + \rho_\Qs^2) S_0- 
 3 \rho_\Qs S_1 +\rho_\Qs\tau_\Qs(  S_0' - \rho_\Qs S_1')}{
  (3-\rho_\Qs) (1-\rho_\Qs )} \right)+\mathcal{O}(n^2). \\
\end{split}
\label{eq:above}
\end{equation}
Using, instead of the $(\rho_\Qs,\tau_\Qs)$ parameters above, the leading terms in \eqref{eq:above} as a new parametrization, 
we get
\begin{equation}
g=\frac{3 (2-\rho_0) \rho_0 }{16 (3-\rho_0)^2}, \quad h=\frac{3 (2-\rho_0) \tau_0 }{16 (3-\rho_0)},
\end{equation}
in terms of new ($n$-independent) parameters $(\rho_0,\tau_0)$. We then obtain
\begin{equation}
a=\frac{3}{2(3\!-\!\rho_0)}\left(1\!+\!\frac{n}{2}\left(\frac{(2\!-\!\rho_0) \rho_0}{3\!-\!2 \rho_0} (2 S_0(\tau_0)\!-\!3 S_1(\tau_0))\!+\! \tau_0 (S_0'(\tau_0)\!-\!\rho_0 S_1'(\tau_0))\right)\right)\!+\!\mathcal{O}(n^2).
\end{equation}
and
\begin{equation}
u=\frac{9 (2-\rho_0)^2}{16 (3-\rho_0)^2}\left(1-3n\frac{
 S_0(\tau_0)- \rho_0 S_1(\tau_0)}{3-2 \rho_0}\right)+\mathcal{O}(n^2).
 \label{eq:u536}
\end{equation}
Setting finally $\rho_0=2(r-1)/r$, we can rewrite the above equations, similarly to parametrization \eqref{eq:gofu}, as 
\begin{equation}
g=\frac{3 (r-1)}{4 (r+2)^2}, \quad h= \frac{3}{8 (r+2)}\tau_0,
\label{gh537}
\end{equation}
while
\begin{equation}
a= \frac{3r}{2(r+2)}\left(1\!+\!\frac{n}{2}\left(\frac{4(r\!-\!1)}{r(4\!-\!r)} (2 S_0(\tau_0)\!-\!3 S_1(\tau_0))\!+\! \tau_0 (S_0'(\tau_0)\!-\!\frac{2}{r}(r\!-\!1) S_1'(\tau_0))\right)\right)\!+\!\mathcal{O}(n^2).
\end{equation}
From \eqref{eq:u536}, we end up with the following:
\begin{prop}
The tree critical surface $\mathcal{T}$ (see Figure~\ref{fig:diagramn1}) may be characterized, at first order in $n$, by
\begin{equation}
\begin{split}
&u=u_{\scriptscriptstyle{\mathcal{T}}}(g,h) = \frac{9}{4(r+2)^2}\left(1 - 3n\frac{r\,S_0\!\left( \tau_0\right) 
- 2(r-1)\,S_1\!\left( \tau_0\right)}{4-r}\right) + \mathcal{O}(n^2)\\
&\hbox{where}\ \ \tau_0 = \frac{8h(r+2)}{3}, \quad r=\frac{3-16g-3\sqrt{1-16g}}{8g},
\end{split}
\label{eq:Tfirstorder}
\end{equation}
\label{prop:Tsurf}
with $S_0$ and $S_1$ as in \eqref{eq:S0S1}.
\end{prop}
Let us now discuss the frontiers of this surface, namely lines 
$\mathcal{N}\cap\mathcal{T}$ and $\mathcal{G}\cap\mathcal{T}$.
\paragraph{The dual non-generic critical line $\boldsymbol{\mathcal{N}\cap\mathcal{T}}$.}
Let us parametrize $g$ as above
\begin{equation}
g=\frac{3 (r-1)}{4 (r+2)^2}.
\label{eq:gta}
\end{equation}
To be on the surface $\mathcal{N}$ imposes $\tau=1$, and therefore $\tau_0=1+\mathcal{O}(n)$. Using
$S_0(1)=\frac{16}{\pi}-5$, $S_1(1)=\frac{16}{9\pi}-\frac{1}{2}$, $S_0'(1)=-\frac{24}{\pi}+8$ and $S_1'(1)=\frac{8}{9\pi}$,
this in turn implies 
\begin{equation}
a= \frac{3r}{2(r+2)}+n\frac{(116-36\pi)r^2+(8-9\pi)r-448+153\pi}{6\pi(4-r)(r+2)}+\mathcal{O}(n^2).
\label{eq:ata}
\end{equation}
Solving \eqref{eq:nongena} in $h$ immediately yields
\begin{equation}
h= h_{\scriptscriptstyle{\mathcal{N}\cap\mathcal{T}}}(g)=\frac{3}{8(r+2)}+n\frac{(24\pi-76)r+57\pi-176}{16\pi (4-r)(r+2)}+\mathcal{O}(n^2).
\label{eq:hta}
\end{equation}
Plugging the values \eqref{eq:gta} and \eqref{eq:hta} in \eqref{eq:usurf} eventually leads to
\begin{equation}
\begin{split}
&u=u_{\scriptscriptstyle{\mathcal{N}\cap\mathcal{T}}}(g)=\frac{9}{4(r+2)^2}-3n\frac{(112-36\pi)r+32-9\pi}{4\pi(4-r)(r+2)^2}
\\ & \qquad \qquad \qquad \qquad \qquad \qquad \qquad \qquad -3n^2 \frac{P(r)}{16\pi^2(4-r)^3(r+2)^2}+
\mathcal{O}(n^3),\\
&\hbox{with}\ P(r) = (1149\pi^2 - 7104\pi + 10976)\,r^3 - (2700\pi^2 - 16128\pi + 24000)\,r^2\\ 
&\qquad\qquad\qquad+ (5463\pi^2 - 32832\pi + 49152)\,r - (5370\pi^2 - 34176\pi + 54272)\\
&\hbox{and}\qquad r=\frac{3-16g-3\sqrt{1-16g}}{8g}.
\\
\end{split}
\label{eq:uta}
\end{equation}
Note that, remarkably, we have access here to the expansion of $u$ \emph{up to second order in $n$}, as
easily checked by verifying that the coefficient of $n^2$ above is insensitive to the (unknown) coefficient 
of $n^2$ in the expansion of $h$. This property can be traced back to the fact that, on the one hand, 
$\partial u/\partial a\vert_{g,h}= 0$
and, on the other hand, $\hat{F}_1$ is independent of $\hat{h}$ at $n=0$. These properties imply that
$\partial_h u_{\scriptscriptstyle{\mathcal{N}}}(g,h_0(g))=0$ for $g$ as in \eqref{eq:gta} and $h=h_0(g)=3/(8(r+2))$ 
as in \eqref{eq:hta} with $n=0$.
Note also that the first two terms in \eqref{eq:uta} agree with the expansion \eqref{eq:Tfirstorder} with $\tau_0=1+\mathcal{O}(n)$,
as they should.

\paragraph{The dual generic critical line $\boldsymbol{\mathcal{G}\cap\mathcal{T}}$.}
Let us first note that, since $3S_0(\tau)-4S_1(\tau)-S_2(\tau)=0$ for arbitrary $\tau$, as trivially checked from their definitions, 
Equation~\eqref{eq:uGgh} for $\mathcal{G}$ can be alternatively rewritten as
\begin{equation}
u_{\scriptscriptstyle{\mathcal{G}}}(g,h) = \frac{3}{4} \sqrt{12g}(1\!-\!\sqrt{12g}) 
\left(1\!-\!3n \left(S_0\!\left(\frac{4h}{\sqrt{3g}}\right) 
\!-\! \frac{9\!-\!10\sqrt{12g}}{6(1\!-\!\sqrt{12g})}\,S_1\!\left(\frac{4h}{\sqrt{3g}}\right)\right)\right)\!+\!\mathcal{O}(n^2).
\label{eq:uGghbis}
\end{equation}
In particular, setting $g=3/64$ (recall \eqref{eq:triplep}), this equation reads
\begin{equation}
u_{\scriptscriptstyle{\mathcal{G}}}\left(\frac{3}{64},h\right) =  \frac{9}{64} - \frac{27}{64} n \left(S_0\!\left(\frac{32h}{3}\right) 
- \,S_1\!\left(\frac{32h}{3}\right)\right) + \mathcal{O}(n^2),
\end{equation}
while \eqref{eq:Tfirstorder} for $r=2$ gives 
\begin{equation}
u_{\scriptscriptstyle{\mathcal{T}}}\left(\frac{3}{64},h\right) = \frac{9}{64} - \frac{27}{64} n \left(S_0\!\left(\frac{32h}{3}\right) 
- \,S_1\!\left(\frac{32h}{3}\right)\right) + \mathcal{O}(n^2).
\end{equation}
We thus find that $u_{\scriptscriptstyle{\mathcal{T}}}\left(\frac{3}{64},h\right)=u_{\scriptscriptstyle{\mathcal{G}}}\left(\frac{3}{64},h\right)+ \mathcal{O}(n^2) $, which 
would naively lead us to affirm that the line
\begin{equation}
g=\frac{3}{64}, \quad u= \frac{9}{64} - \frac{27}{64} n \left(S_0\!\left(\frac{32h}{3}\right) - \,S_1\!\left(\frac{32h}{3}\right)\right) + \mathcal{O}(n^2)
\end{equation}
for varying $h$ is the critical line $\mathcal{G}\cap\mathcal{T}$ at first order in $n$.
The fact that this conclusion cannot be stated is visible by letting $g$ vary as 
$g=\frac{3}{64}(1+\mu(h) n)+\mathcal{O}(n^2)$.
By expanding \eqref{eq:uGghbis} in $n$, we indeed get 
\begin{equation}
u_{\scriptscriptstyle{\mathcal{G}}}\left(g,h\right) =  \frac{9}{64} - \frac{27}{64} n \left(S_0\!\left(\frac{32h}{3}\right) 
- \,S_1\!\left(\frac{32h}{3}\right)+\frac{\mu(h)}{3}\right) + \mathcal{O}(n^2),
\end{equation}
and similarly, by expanding \eqref{eq:Tfirstorder},
we obtain
\begin{equation}
u_{\scriptscriptstyle{\mathcal{T}}}\left(g,h\right) =  \frac{9}{64} - \frac{27}{64} n \left(S_0\!\left(\frac{32h}{3}\right) 
- \,S_1\!\left(\frac{32h}{3}\right)+\frac{\mu(h)}{3}\right) + \mathcal{O}(n^2).
\end{equation}
We thus see that letting $\mu(h)$ vary with $h$ provides an equally good candidate for the critical line 
$\mathcal{G}\cap\mathcal{T}$ at first order in $n$. 
We can thus write
\begin{equation}
\begin{split}
&g= g_{\scriptscriptstyle{\mathcal{G}\cap\mathcal{T}}}(h)=\frac{3}{64}\big(1+\mu_{\scriptscriptstyle{\mathcal{G}\cap\mathcal{T}}}(h) n\big)+\mathcal{O}(n^2)\\
&u=u_{\scriptscriptstyle{\mathcal{G}\cap\mathcal{T}}}(h) =  \frac{9}{64} - \frac{27}{64} n \left(S_0\!\left(\frac{32h}{3}\right) 
- \,S_1\!\left(\frac{32h}{3}\right)+\frac{\mu_{\scriptscriptstyle{\mathcal{G}\cap\mathcal{T}}}(h)}{3}\right) + \mathcal{O}(n^2),\\
\end{split}
\label{eq:muofh}
\end{equation}
for some unknown function $\mu_{\scriptscriptstyle{\mathcal{G}\cap\mathcal{T}}}(h)$.
The knowledge of the true critical line at first order in $n$
would in practice require the knowledge of the $\mathcal{O}(n^2)$ term in the expansions
for $u_{\scriptscriptstyle{\mathcal{T}}}$ and $u_{\scriptscriptstyle{\mathcal{G}}}$ above. So far, we only know from the exact solution
at $h=0$ of Section~\ref{sec:stuffedquads} that $\mu_{\scriptscriptstyle{\mathcal{G}\cap\mathcal{T}}}(0)=0$.

\paragraph{The triple point.}
The situation of the triple point is more favorable. From the expansion \eqref{eq:ata} for $a$ and that, \eqref{eq:hta}, for
$h$, valid on $\mathcal{N}\cap\mathcal{T}$, we can fix the value of the parameter $r$ so as to be also on the line 
$\mathcal{N}\cap\mathcal{G}$ by demanding that $h/a=h^*$, with $h^*$ as in \eqref{eq:ghstar}. This 
yields
\begin{equation}
r=2+\left(17-\frac{160}{3\pi}\right) n+ \mathcal{O}(n^2).
\end{equation}
Plugging this value in \eqref{eq:gta}, \eqref{eq:hta}  and \eqref{eq:uta} gives the coordinates of the triple point
\begin{equation}
\begin{split}
&g=\frac{3}{64}+\left( \frac{51}{128}-\frac{5}{4\pi}\right) n+ \mathcal{O}(n^2), \\
&h=\frac{3}{32}+\left( \frac{27}{64}-\frac{21}{16\pi}\right) n+ \mathcal{O}(n^2), \\
&u=\frac{9}{64}+\left( \frac{45}{64}-\frac{9}{4\pi}\right) n+ \mathcal{O}(n^2). \\
\end{split}
\label{eq:triplen}
\end{equation}
From $g$ and $h$ above we deduce that
$\mu_{\scriptscriptstyle{\mathcal{G}\cap\mathcal{T}}}\left(\frac{3}{32}\right)=\frac{17}{2}-\frac{80}{3\pi}$
in \eqref{eq:muofh}.

\subsection{Phase diagram and string susceptibility exponent values}
\label{sec:conclusion}
Figure~\ref{fig:diagramn1} presents the phase diagram in the $(u,g,h)$ space as obtained from our analysis
above for general $n$. The displayed critical surfaces, lines and points are those for $n=1$: the surface $\mathcal{N}$
and the line $\mathcal{N}\cap\mathcal{G}$ are obtained from the exact parametrizations of Proposition~\ref{prop:Nsurf} 
and Equation~\eqref{eq:dilute}. The surfaces $\mathcal{G}$ and $\mathcal{N}$, the line $\mathcal{N}\cap\mathcal{T}$
and the triple point are obtained by setting $n=1$ in the first order expressions of Propositions~\ref{prop:Gsurf} 
and \ref{prop:Tsurf} and Equations~\eqref{eq:gta}, \eqref{eq:hta}, \eqref{eq:uta} and \eqref{eq:triplen}. Note that the connections with the exact 
surface and line $\mathcal{N}$ and $\mathcal{N}\cap\mathcal{G}$ are numerically very good, which seems to indicate that the
first order expressions are indeed accurate approximations at $n=1$. Finally, the line $\mathcal{G}\cap\mathcal{T}$ was
obtained by setting $n=1$ in Equation~\eqref{eq:muofh}, with $\mu_{\scriptscriptstyle{\mathcal{G}\cap\mathcal{T}}}(h)$
interpolating linearly between its known values \
$\mu_{\scriptscriptstyle{\mathcal{G}\cap\mathcal{T}}}(h\!=\!0)=0$ and 
$\mu_{\scriptscriptstyle{\mathcal{G}\cap\mathcal{T}}}(h\!=\!\frac{3}{32})=\frac{17}{2}-\frac{80}{3\pi}$.

We also indicated in Figure~\ref{fig:diagramn1} the value of the string susceptibility exponent $\gamma_{\text{str}}$ in the 
various phases. These values follow from the general analysis of \cite{DG25} for generating functions defined by a 
substitution relation as follows. 

At fixed $g$ and $h$, let us set
\begin{equation}
y:=u\,F_1(g,h,u)=1-a, \quad z:=u, \quad 
\phi(\tau):=\frac{1}{1-\tau}\, \hat{F}_1\!\left(\frac{g}{(1-\tau)^2},\frac{h}{1-\tau}\right).
\label{eq:DGident}
\end{equation}
Then the substitution relation \eqref{eq:subst} for $k=1$ takes precisely the form
\begin{equation}
y=z\,\phi(y)
\label{eq:DGform}
\end{equation}
of \cite[Eq.~(4.3)]{DG25}. 
This form has a direct combinatorial meaning: $\phi(\tau)$ is the generating function for blocks, viewed as maps with faces of
degree two and four, with rigid loops visiting some of the faces of degree four only, and 
\emph{with a weight $\tau$ per diangle}. This 
generating function is related to the generating function $\hat{F}_1$ of rooted planar quadrangulations with rigid loops 
as follows: since adjacent diangles in a block form bundles of multiple edges, we may squeeze these bundles into a
single uncrossed edge so as to obtain a map enumerated by $\hat{F}_1$. The weight contribution of the bundles of diangles
is recovered by attaching the weight $\sum_{\ell=0}^\infty\tau^\ell=1/(1-\tau)$ per uncrossed edge (here $\ell$ is 
the arbitrary number of 
diangles in a bundle). 
By simple edge counting (see Section~\ref{sec:discussion} below for a similar argument) this amounts to the 
rescaling $(g,h)\to(g/(1-\tau)^2,h/(1-\tau))$ together with a global prefactor $1/(1-\tau)$. This explains the expression for 
$\phi(\tau)$ in \eqref{eq:DGident} above. In particular, $[\tau^i]\phi(\tau)$ enumerates blocks with $i$ attachment points.

As for $y=uF_1$, it is the generating function for a cylindrical cell together with everything attached to its interior boundary, 
which can be viewed as the tree of blocks of \cite{DG25} with a weight $z=u$ per block.
In this language, the three critical regimes of 
\cite{DG25} are exactly those encountered in the present paper. When $\tau$ increases from $0$, the point 
$(\hat{g},\hat{h})=(g/(1-\tau)^2,h/(1-\tau))$ follows the trajectory $\hat{g}=\frac{g}{h^2}\hat{h}^2$ 
described in Section~\ref{sec:substitution} 
and reaches, for some $\tau=\tau_\phi$, the critical line of the model at $u=0$, where $\hat{F}_1$ has a 
singularity of the form\footnote{Note that a parametrization of the $O(n)$ loop model, alternative to \eqref{eq:nbparam}, is 
$n=-2\cos(\pi g)$ where $g$ is the so-called Coulomb gas coupling constant \cite{zbMATH03959008}, with $g=1-b\in[1/2,1[$ for the dense phase,
and $g=1+b\in [1,3/2]$ for the dilute one. In terms of the SLE$_\kappa$ parameter, we have 
$\kappa=4/g \in [8/3,4]$ for the dilute phase
and $\kappa=4/g \in\ ]4,8]$ for the dense phase. The Liouville
quantum gravity parameter $\gamma$ is given by $\gamma^2=4/(1+b)$ for the dilute $O(n)$ model, and
 $\gamma^2=4(1-b)$ for the dense $O(n)$ model. In terms of this parameter $\gamma$, the singularity exponent 
 is $\alpha=4/\gamma^2 \in [1,2]$.}  
 $(\tau_\phi-\tau)^{\alpha}$ with $\alpha=1-\gamma_{\text{str}}$, $\gamma_{\text{str}}$ being the string 
susceptibility exponent of the $u=0$ model at the point reached -- see Figure~\ref{fig:diagu0n1}.

The \emph{subcritical} regime of \cite{DG25}, where this singularity is reached before the tree critical point 
$\phi(y_c)=y_c\phi'(y_c)$ (which is nothing but our condition $\partial u/\partial a\vert_{g,h}=0$), 
corresponds to the surfaces $\mathcal{N}$ and $\mathcal{G}$ and to the line $\mathcal{N}\cap\mathcal{G}$: 
the value $\gamma_{\text{str}} = -b/(1-b)$ of the usual dense phase extends to the whole surface $\mathcal{N}$, deprived
of its boundaries $\mathcal{N}\cap\mathcal{G}$ and $\mathcal{N}\cap\mathcal{T}$; the value $\gamma_{\text{str}} = -b$ of 
the usual dilute point extends to the whole line $\mathcal{N}\cap\mathcal{G}$, deprived of the triple 
point; and the value $\gamma_{\text{str}} = -1/2$ of the usual pure gravity critical line extends to the 
whole surface $\mathcal{G}$, deprived of its boundaries $\mathcal{N}\cap\mathcal{G}$ and 
$\mathcal{G}\cap\mathcal{T}$. 

The \emph{supercritical} regime of \cite{DG25}, where the tree critical point is reached 
first, is the tree critical surface $\mathcal{T}$, deprived of its boundaries $\mathcal{N}\cap\mathcal{T}$ 
and $\mathcal{G}\cap\mathcal{T}$, with the exponent $\gamma_{\text{str}} =1/2$ of trees. 

Finally, the \emph{critical} regime of \cite{DG25}, where the singularity of $\phi$ and the tree critical point coincide, corresponds 
to the lines $\mathcal{N}\cap\mathcal{T}$, $\mathcal{G}\cap\mathcal{T}$ and to the triple point. There,  
from \cite[Eq.~(4.9)]{DG25}, we have $1-\gamma_{\text{str}}=1/\alpha$, \emph{i.e.}, 
the exponent $\gamma_{\text{str}}$ is linked to that 
of the ``parent'' surface or line by the Liouville duality relation $\gamma_{\text{str}} 
\leftrightarrow \gamma_{\text{str}}'=\frac{\gamma_{\text{str}}}{\gamma_{\text{str}}-1}$. 
This yields the values $\gamma_{\text{str}} =b, 1/3$ and $b/(1+b)$ for, respectively, the dual non-generic critical line 
$\mathcal{N}\cap\mathcal{T}$, the dual generic critical line $\mathcal{G}\cap\mathcal{T}$ and the triple 
point, dual to the values $-b/(1-b), -1/2$ and $-b$ of $\mathcal{N}$, $\mathcal{G}$ and 
$\mathcal{N}\cap\mathcal{G}$. 

Note that, when $n\to0$, \emph{i.e.}, $b\to1/2$, the value of 
$\gamma_{\text{str}}$ inside the domain $\mathcal{G}$ (respectively $\mathcal{T}$ and 
$\mathcal{G}\cap\mathcal{T}$) becomes \emph{identical} to that in the intersection of this domain with 
the surface $\mathcal{N}$, \emph{i.e.}, $\mathcal{N}\cap\mathcal{G}$ (respectively 
$\mathcal{N}\cap\mathcal{T}$ and the triple point). This is expected since, for $n\to 0$, $F_1$ is 
independent of $h$, hence it is constant along any vertical line in the $(u,g,h)$ space.

\section{Extension of the model}
\label{sec:discussion}
Let us conclude this paper by discussing a possible extension of our problem of rigid loops.
In what we considered so far, we prevented loops from entering the cylindrical cells,
implying that any given loop remains in a single block. We may now generalize our model by
allowing loops to also enter cylindrical cells: more precisely, if a loop enters an annulus by crossing one of the two special quadrangles forming it, we again impose that the loop goes straight within this special quadrangle (rigid loop) so
that it enters the block incident to the other boundary of the annulus. Since the blocks are arranged in a tree-like structure, 
the loop must eventually reenter its original block by crossing the second special quadrangle forming the annulus, now
from the second block to the first one. Let us give the weight $u'$ to any such annulus visited by a loop:
our study of previous sections corresponds to setting $u'=0$. 

For arbitrary $u'$, we denote as before by $F_k(g,h,u,u')$ the generating function of rooted planar stuffed 
quadrangulations with a  boundary of length $2k$, equipped with self- and mutually avoiding rigid loops 
(the root face being as before unvisited and receiving no weight),  
with weights $g$, $h$, $u$, $u'$ per, respectively, unvisited quadrangle, visited quadrangle, unvisited annulus and 
visited annulus, and with a weight $n$ per loop. We have the following extension of Proposition~\ref{prop:subst}:

\begin{prop}[Substitution relation]
\label{prop:substextend}
Let $\hat{F}_k(\hat{g},\hat{h}):=F_k(\hat{g},\hat{h},0,0)$ be the generating functions of the original rigid loop model without
cylindrical cells. 
Define
\begin{equation}
\hat{G}_1(\hat{g},\hat{h}):= 1+ \frac{\hat{F}_1(\hat{g},\hat{h})-1-\hat{g}\, \hat{F}_2(\hat{g},\hat{h})}{n}.
\label{eq:G1def}
\end{equation}
For all $k\geq 1$, we have the substitution relation:
\begin{equation}
F_k(g,h,u,u') = a^{-k}\,\hat{F}_k(\hat{g},\hat{h}), \ \ g=a^2\hat{g}, \ \ h=a\, a'\,\hat{h}, 
\ \ u=\frac{a(1-a)}{\hat{F}_1(\hat{g},\hat{h})}, \ \ u'=\frac{a'(1-a')}{\hat{G}_1(\hat{g},\hat{h})}.
\label{eq:substextend}
\end{equation}
\end{prop}
\begin{proof} For conciseness, we give a somewhat more informal proof than that of Proposition~\ref{prop:subst}, here
via a simple substitution argument. We first denote by $G_1(g,h,u,u')$ the generating function of rooted planar stuffed quadrangulations with a boundary of length $2$, 
equipped with self- and mutually avoiding rigid loops, now with \emph{its boundary face visited by a loop}, which 
\emph{does not receive} the weight $n$ (as before, the root face receives no weight) -- see Figure~\ref{fig:slide} right item. 
\begin{figure}[h]
  \centering
  \fig{.8}{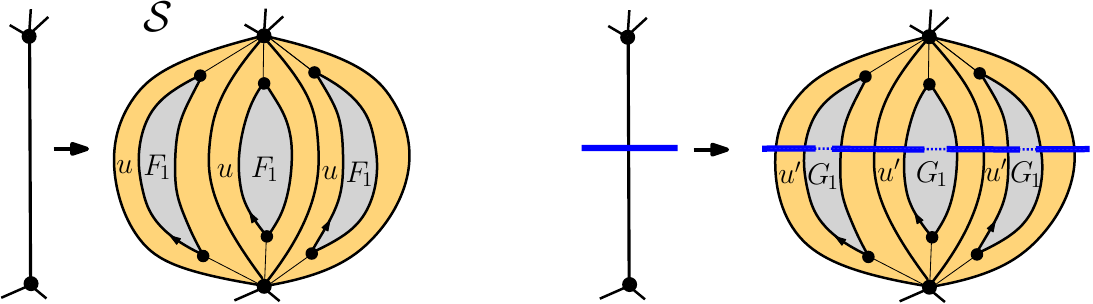}
   \caption{Left: a schematic picture of the replacement of an uncrossed edge in $\mathcal{M}_0$ by a sequence
   $\mathcal{S}$ of $\ell$ maps with a boundary of length $2$ enumerated by $u\, F_1(g,h,u,u')$ (here $\ell=3$):
   each map in the sequence is formed of an annulus (weight $u$) surrounding an arbitrary map 
   with a boundary of length $2$ (grey domain, enumerated by $F_1(g,h,u,u')$). Right: a similar replacement of 
   a crossed edge by a sequence of maps with a boundary of length $2$ enumerated by $u'\, G_1(g,h,u,u')$.
     }
    \label{fig:substitution}
\end{figure}
It is then easily seen that,
thanks to the two-quadrangle structure of the annuli, which transmits the rooting, a 
configuration $\mathcal{M}$ enumerated by $F_k(g,h,u,u')$ (respectively by $G_1(g,h,u,u')$) is obtained 
from a configuration $\mathcal{M}_0$ without annuli, enumerated by $F_k(g,h,0,0)$ (respectively by $G_1(g,h,0,0)$)
by replacing each edge left \emph{uncrossed}
by the loops by a (possibly empty) sequence $\mathcal{S}$ of rooted maps with a boundary 
of length $2$ enumerated by $u\, F_1(g,h,u,u')$ -- see Figure~\ref{fig:substitution} --  and by similarly replacing
each \emph{crossed} edge by a sequence of rooted maps with a boundary 
of length $2$ enumerated by $u'\, G_1(g,h,u,u')$ 
(note here that, to avoid an 
overcounting of the $n$ factors, it is important that in $G_1$, the loop crossing the boundary does not receive the weight $n$).
Summing over the arbitrary length $\ell$ of the sequence $\mathcal{S}$, this leads us to assign a weight 
$a^{-1}:=\sum_{\ell=0}^\infty (u\, F_1(g,h,u,u'))^\ell=1/(1-u\, F_1(g,h,u,u'))$ to each uncrossed edge of $\mathcal{M}_0$ and
similarly a weight $a'^{-1}:=1/(1-u'\, G_1(g,h,u,u'))$ to each crossed edge.
\begin{figure}[h]
  \centering
  \fig{.8}{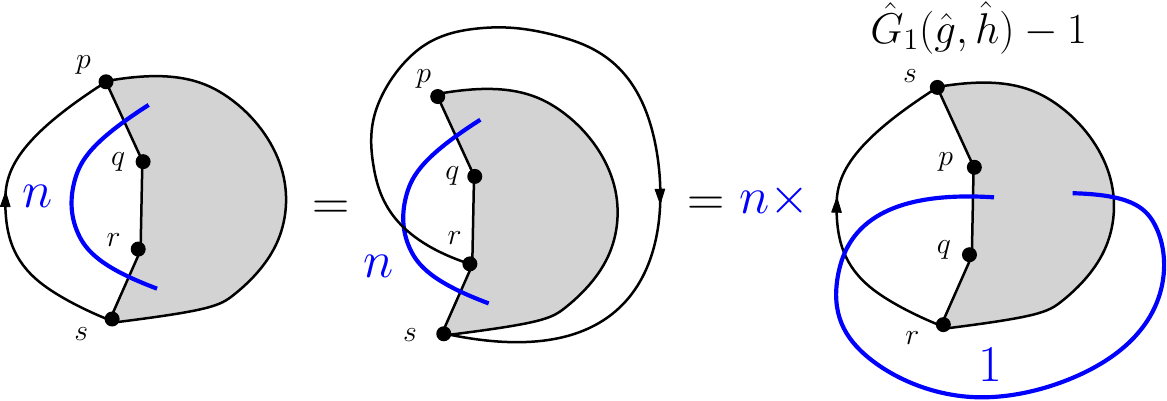}
   \caption{Left: a schematic picture of a quadrangulation with a boundary of length $2$ not visited by a loop, 
   for which the quadrangle on the right of the root edge is visited by a loop (with weight $n$). Center: its deformation
   by sliding the root edge. Right: the same map as in the center, now viewed as a quadrangulation with a boundary of 
   length $2$ visited by a loop (weight $1$) and at least one quadrangle, hence enumerated by $\hat{G}_1(\hat{g},\hat{h})-1$.
     }
    \label{fig:slide}
\end{figure}

If we now denote by $N_u$ and $N_v $ the numbers of unvisited and visited quadrangles in $\mathcal{M}_0$, and 
by $E_u$ and $E_c$ the numbers of uncrossed and crossed edges, we have, by a simple counting of the edges
incident to each face:
\begin{itemize}
\item[-]{if $\mathcal{M}_0$ is a configuration enumerated by $F_k(g,h,0,0)$: $4 N_u+2N_v+2k=2E_u$ and $2N_v=2 E_c$, hence
\begin{equation}
E_u=2 N_u+N_v+k, \qquad E_c=N_v,
\label{eq:countFk}
\end{equation}}
\item[-]{if $\mathcal{M}_0$ is a configuration enumerated by $G_1(g,h,0,0)$: $4 N_u+2N_v=2E_u$ and $2N_v+2=2 E_c$, hence
\begin{equation}
E_u=2 N_u+N_v, \qquad E_c=N_v+1.
\label{eq:countG1}
\end{equation}}
\end{itemize}
Transferring the weights on the edges of $\mathcal{M}_0$ to weights on its faces, the above construction immediately leads
to the substitution relations: 
\begin{equation}
\begin{split}
&F_k(g,h,u,u') = a^{-k}\,\hat{F}_k\left(\frac{g}{a^2},\frac{h}{a\, a'},0,0\right), \quad a:=1-u\, F_1(g,h,u,u'),\\
&G_1(g,h,u,u') = a'^{-1}\,\hat{G}_1\left(\frac{g}{a^2},\frac{h}{a\, a'},0,0\right), \quad
a':=1-u'\, G_1(g,h,u,u').\\
\end{split}
\end{equation}
Equation~\eqref{eq:substextend} follows via the identification 
$\hat{G}_1(\hat{g},\hat{h})=G_1(\hat{g},\hat{h},0,0)$.

It remains to show that $\hat{G}_1(\hat{g},\hat{h})$ is given by \eqref{eq:G1def}. This formula is obtained by
classifying the configurations enumerated by $\hat{F}_1(\hat{g},\hat{h})$ as follows: the map may have no quadrangle 
(weight $1$), otherwise the quadrangle on the right of the root edge may be unvisited or visited by a loop. 
If it is unvisited, it has weight $\hat{g}$ and removing it builds a map with a boundary of length $4$, enumerated
by $\hat{F}_2(\hat{g},\hat{h})$. If the quadrangle is visited by a loop (with weight $n$), we slide the root edge as shown
in Figure~\ref{fig:slide} and get a configuration with a boundary of length $2$ which is now visited by a loop, and which contains
at least a (visited) quadrangle, hence is enumerated by $\hat{G}_1(\hat{g},\hat{h})-1$. All these transformations
being clearly reversible, we get the relation 
\begin{equation}
\hat{F}_1(\hat{g},\hat{h})=1+\hat{g}\hat{F}_2(\hat{g},\hat{h})+n(\hat{G}_1(\hat{g},\hat{h})-1),
\end{equation}
which is nothing but \eqref{eq:G1def}.
\end{proof} 
Changing variables from $(g,h,u,u')$ to $(\hat{g},\hat{h},a,a')$, the study of the extended problem again boils 
down eventually to the understanding of the model without cylindrical cells, as studied in \cite{BBG12}. This time
however, the knowledge of both $\hat{F}_1$ and $\hat{F}_2$ is required.

\section*{Acknowledgements} 
EG is partially supported by the ANR  grant CartesEtPlus ANR-23-CE48-0018. We used Claude (Anthropic) and 
Mathematica as assistants for symbolic and numerical computations, for cross-checking formulas 
and for the preparation of some of the figures. All mathematical statements, proofs,
references and final wording were checked and approved by the authors,
who take full responsibility for the content of the manuscript.
\appendix
\section{Singularity of $\boldsymbol{F_1}$ for stuffed quadrangulations}
\label{app:A}
The singularity of $F_1(g,u)$ when we approach the critical lines \eqref{eq:uofg} and \eqref{eq:gofu} is best obtained
by setting $\hat{g}=(1-\sigma^2)/12$ with $0\leq \sigma \leq 1$, which yields, from \eqref{eq:Rquadsol}, 
$\hat{R}_1=2/(1+\sigma)$, hence gives the rational parametrization of \eqref{eq:Raparam}
\begin{equation}
g=\frac{1}{12}(1-\sigma^2)a^2, \quad u= \frac{3}{4}\, \frac{a(1-a)(1+\sigma)^2}{1+2\sigma}, \quad
F_1=\frac{4}{3}\, \frac{1+2\sigma}{a(1+\sigma)^2}.
\label{eq:rationalparam}
\end{equation}
Let us first consider the approach to the pure gravity critical line \eqref{eq:uofg} at \emph{fixed} $g\geq 3/64$.
Solving the first identity in \eqref{eq:rationalparam} for $a$ gives
\begin{equation}
a=a(\sigma):=\frac{\sqrt{12g}}{\sqrt{1-\sigma^2}}.
\end{equation}
The pure gravity critical line corresponds to setting $\sigma=0$ (so that $\hat{g}=1/12$) and the approach to this line
is therefore described by the small $\sigma$ expansion of $u$ and $F_1$ above with $a= a(\sigma)$, namely
\begin{equation}
\begin{split}
& u=u(g)-\frac{3}{2}\sqrt{12g}\left(\sqrt{12g}-\frac{3}{4}\right) \sigma^2 -\frac{3}{2}\sqrt{12g}\left(1-\sqrt{12g}\right) \sigma^3+\mathcal{O}(\sigma^4) \\
& F_1= \frac{4}{3}\frac{1}{\sqrt{12g}}-\frac{2}{\sqrt{12g}}\sigma^2+\frac{8}{3}\frac{1}{\sqrt{12g}} \sigma^3+\mathcal{O}(\sigma^4)\\
\end{split}
\end{equation}
with $u(g)$ as in \eqref{eq:uofg}. For $g>3/64$, the coefficient of $\sigma^2$ in the expansion for $u$ does not vanish, so
that $\sigma\propto (u(g)-u)^{1/2}$ and the dominant \emph{singular} term in the expansion of $F_1$ comes from the terms of order
$\sigma^3$, hence is proportional to $(u(g)-u)^{3/2}$. 
For $g=3/64$, the coefficient of $\sigma^2$ in the expansion for $u$ vanishes, 
so that $\sigma\propto (u(3/64)-u)^{1/3}$ with $u(3/64)=9/64$. The dominant singular term in the expansion of $F_1$ is now the 
term of order $\sigma^2$, proportional to $(9/64-u)^{2/3}$.

Let us now consider the approach to the tree critical line \eqref{eq:gofu} at \emph{fixed} $u\geq 9/64$.
Solving the second identity in \eqref{eq:rationalparam} for $a$ gives\footnote{Here we take the branch 
$a\geq1/2$ since the tree critical line corresponds to $a= \frac{3\hat{R}_1}{2(\hat{R}_1+2)}\in[1/2,3/4]$ as $\hat{R}_1\in[1,2]$.}
\begin{equation}
a=\bar{a}(\sigma):=\frac{1}{2}+\frac{1}{2}\sqrt{1-\frac{16 (1+2\sigma)}{3 (1+\sigma )^2}\, u}.
\end{equation}
The tree critical line corresponds to setting $a= \frac{3\hat{R}_1}{2(\hat{R}_1+2)}=\frac{3}{2(2+\sigma)}$.
Solving $\bar{a}(\sigma)=\frac{3}{2(2+\sigma)}$ yields
\begin{equation}
\sigma=\sigma(u):=\frac{8 \sqrt{u}-3}{3-4 \sqrt{u}}.
\end{equation}
The approach to the tree critical line is now described by the expansion of $g$ and $F_1$ as in \eqref{eq:rationalparam} 
with $a=\bar{a}(\sigma)$, when $\sigma\to \sigma(u)$, namely
\begin{equation}
\begin{split}
& g=g(u)- \frac{\left(3-4 \sqrt{u}\right)^4 \left(8 \sqrt{u}-3\right)}{2304 \sqrt{u}\, (1-2 \sqrt{u})^2} (\sigma-\sigma(u))^2
+\mathcal{O}((\sigma-\sigma(u))^3) \\
& F_1= \frac{4 \sqrt{u}-1}{2 u}-\frac{\left(3-4 \sqrt{u}\right)^2 \left(8 \sqrt{u}-3\right)}{48 u^{3/2}(1-2\sqrt{u})}
  (\sigma-\sigma(u))+\mathcal{O}((\sigma-\sigma(u))^2) \\
\end{split}
\end{equation}
with $g(u)$ as in \eqref{eq:gofu}. For $u>9/64$, the coefficient of $(\sigma-\sigma(u))^2$ in the expansion for $g$ does not vanish, so
that $(\sigma-\sigma(u))\propto (g(u)-g)^{1/2}$ and the dominant \emph{singular}
term in the expansion of $F_1$ is the term of order
$(\sigma-\sigma(u))$, proportional to $(g(u)-g)^{1/2}$. 

\section{Canonical partition function for stuffed quadrangulations}
\label{app:B}
In this appendix, we derive an expression for the \emph{canonical} partition function of stuffed quadrangulations
without loops. By this we mean that we enumerate rooted planar stuffed quadrangulations with a \emph{fixed total number $N$
of cells}, \emph{i.e.}, quadrangles and annuli, and with a weight $x$ per annulus, hence grand-canonical w.r.t.\ the number of
annuli. This is done by setting
\begin{equation}
u=g\, x
\end{equation}
and extracting the term
\begin{equation}
M_N(x):=[g^N]F_1(g,u{=}g\,x).
\end{equation}
Clearly, $M_N$ is a polynomial of degree $N$ in $x$. The duality line $x=3$ corresponds to the dashed line in
Figure~\ref{fig:diagh0}, which passes through the dual critical point.

We start from Equation~\eqref{eq:R1F1sym}, which determines $F_1=F_1(g,u)$ and $R_1=R_1(g,u)$:
\begin{equation}
F_1 =R_1-g R_1^3, \qquad 
R_1=1+u F_1 R_1+3gR_1^2. 
\label{eq:appF1R1}
\end{equation}
Introducing
\begin{equation}
\zeta:=g\, R_1^2,
\end{equation}
we obtain from \eqref{eq:appF1R1} that
\begin{equation}
F_1=R_1(1-\zeta), \qquad  R_1=R(\zeta):=1+x\, \zeta(1-\zeta)+3\zeta,
\label{eq:Rofzeta}
\end{equation}
hence
\begin{equation}
\zeta=g\, \Phi(\zeta)\ \ 
\hbox{with}\ \ 
\Phi(\zeta):=\big(1+x\, \zeta(1-\zeta)+3\zeta\big)^2
\end{equation}
while
\begin{equation}
F_1=F(\zeta):=(1+3\zeta)(1-\zeta)+x\, \zeta(1-\zeta)^2.
\end{equation}

\bigskip
We recognize here a generalization of the problem treated by Walsh and Lehman in \cite{WalshLehman75III}
counting rooted planar maps which are loopless \emph{or} isthmusless ($x=-1$) and rooted planar maps which 
are loopless \emph{and} isthmusless ($x=-2$). We can therefore repeat their analysis and 
use a Lagrange inversion formula to state that
\begin{equation}
F(\zeta)=F(0)+\sum_{N=1}^\infty \frac{g^N}{N!}\ \frac{d^{N-1}}{d\zeta^{N-1}} \Big(F'(\zeta)\Phi^N(\zeta)\Big)\Big\vert_{\zeta=0},
\end{equation}
and therefore
\begin{equation}
M_N(x)=\frac{1}{N}[\zeta^{N-1}] \Big(F'(\zeta)\Phi^N(\zeta)\Big), \quad N\geq 1.
\label{eq:MNzeta}
\end{equation}

\bigskip
Using $F'(\zeta)=(2+x)-2(3+2x)\zeta+3x\, \zeta^2$, we deduce that
\begin{equation}
M_N(x)=\frac{1}{N}\Big((2+x)[\zeta^{N-1}] \Phi^N(\zeta)-2(3+2x)[\zeta^{N-2}] \Phi^N(\zeta)+3x[\zeta^{N-3}] \Phi^N(\zeta)\Big).
\end{equation}
Writing
\begin{equation}
\begin{split}
\Phi^N(\zeta)&=\big(1+(3+x)\zeta-x\, \zeta^2\big)^{2N}\\
&= \sum_{r=0}^{2N}\big(1+(3+x) \zeta\big)^{2N-r}(-x\, \zeta^2)^r \binom{2N}{r},\\
\end{split}
\end{equation}
we have, for $0\le k\le 2N$,
\begin{equation}
[\zeta^k]\Phi^N(\zeta)=\sum_{r=0}^{\lfloor \tfrac{k}{2}\rfloor}(3+x)^{k-2r}\binom{2N-r}{k-2r}(-x)^r\binom{2N}{r},
\end{equation}
so that
\begin{equation}
\begin{split}
M_N(x)=\frac{1}{N}\Bigg\{ &(2+x)\sum_{r=0}^{\lfloor \tfrac{N-1}{2}\rfloor}(3+x)^{N-1-2r}\binom{2N-r}{N-1-2r}(-x)^r\binom{2N}{r}\\
&\ \ -2(3+2x)\sum_{r=0}^{\lfloor \tfrac{N-2}{2}\rfloor}(3+x)^{N-2-2r}\binom{2N-r}{N-2-2r}(-x)^r\binom{2N}{r}\\
&\qquad \qquad +3x \sum_{r=0}^{\lfloor \tfrac{N-3}{2}\rfloor}(3+x)^{N-3-2r}\binom{2N-r}{N-3-2r}(-x)^r\binom{2N}{r}\Bigg\},\\
\end{split}
\label{eq:MN}
\end{equation}
or equivalently\footnote{Note that for $N-3-2r=-1$ (respectively for $N-3-2r=-2$), the third term (respectively the set of the
second and third terms) in the bracket vanishes, hence the overall exponent of $(3+x)$ actually stays positive or zero.}
\begin{equation}
\begin{split}
M_N(x)&=\frac{1}{N}\sum_{r=0}^{\lfloor \tfrac{N-1}{2}\rfloor}(3+x)^{N-3-2r}(-x)^r
\frac{(2N)!}{(N-1-2r)!(N+3+r)!r!}\\ 
&  \qquad \qquad \qquad \Big\{(2+x)(3+x)^2(N+3+r)(N+2+r)\\
&  \qquad \qquad \qquad \qquad \qquad -2(3+2x)(3+x)(N+3+r)(N-1-2r)\\
& \qquad  \qquad \qquad \qquad \qquad \qquad \qquad \qquad +3x(N-1-2r)(N-2-2r)\Big\}.\\
\end{split}
\label{eq:MNbis}
\end{equation}
This formula simplifies drastically for $x=-1$ (see \cite[Eq.(6)]{WalshLehman75III}) and for $x=-2$  (see \cite[Eq.(7)]{WalshLehman75III}).

\medskip
Let us now describe the critical lines of Figure~\ref{fig:diagh0} in terms of the variable $x$. Solving $u(g)=x\, g$, with $u(g)$ and 
$\tfrac{3}{64}\leq g\leq \tfrac{1}{12}$ as in \eqref{eq:uofg}, yields the pure gravity critical line
\begin{equation}
g=g_{\text{crit}}(x)=\frac{27}{4(9+x)^2}, \quad \hbox{for}\ 0\leq x\leq 3.
\label{eq:gcritsub}
\end{equation}
Similarly, solving $g(x\, g)= g$, with $g(u)$ and $\tfrac{9}{64}\leq x\, g\leq \tfrac{1}{4}$ as in \eqref{eq:gofu}, yields the tree
critical line
\begin{equation}
g=g_{\text{crit}}(x)=\frac{x}{4(1+x)^2}, \quad \hbox{for}\ x \geq 3.
\label{eq:gcritsup}
\end{equation}
The two determinations of $g_{\text{crit}}(x)$ coincide at $x=3$ with $g_{\text{crit}}(3)=\tfrac{3}{64}$, corresponding
to the dual critical point of Section~\ref{sec:stuffedquads}.
From our analysis of singularities in that section and Appendix~\ref{app:A}, we have the large $N$ behaviour
\begin{equation}
M_N(x) \propto \left\{
\begin{matrix}
\frac{\displaystyle{g_{\text{crit}}(x)^{-N}}}{\displaystyle{N^{5/2}}}  & \hbox{for}\  0\leq x< 3, \\ & \\
\frac{\left(\displaystyle{3/64}\right)^{\scriptstyle{-N}}}{\displaystyle{N^{5/3}}}  & \hbox{for}\  x=3, \\ & \\
\frac{\displaystyle{g_{\text{crit}}(x)^{-N}}}{\displaystyle{N^{3/2}}}  & \hbox{for}\  x> 3. \\
\end{matrix} \right.
\end{equation}
The values \eqref{eq:gcritsub} and \eqref{eq:gcritsup} for $g_{\text{crit}}(x)$ can be obtained alternatively
by writing \eqref{eq:MNzeta} as a contour integral over $\zeta$:
\begin{equation}
M_N(x)=\frac{1}{2\text{i}\pi N}\oint\frac{d\zeta}{\zeta^{N}} F'(\zeta)\Phi^N(\zeta),
\label{eq:MNoint}
\end{equation}
which grows exponentially at large $N$ like $(\Phi(\zeta^*)/\zeta^*)^N$ where $\zeta^*$ is the saddle point 
of the integrand closest to the origin. The saddle point condition reads $\frac{d}{d\zeta}\log(\Phi(\zeta)/\zeta)=0$, or 
equivalently $ \Phi(\zeta)=\zeta\, \Phi'(\zeta)$, which translates into the factorized condition
\begin{equation}
(1-3\zeta)(1-x\zeta)=0,
\end{equation}
so that $\zeta^*=1/3$ for $x\leq 3$ and $\zeta^*=1/x$ for $x\geq 3$.
This leads to \eqref{eq:gcritsub} and \eqref{eq:gcritsup} via the identification $g_{\text{crit}}(x)=(\Phi(\zeta^*)/\zeta^*)^{-1}$,
namely
\begin{equation}
g_{\text{crit}}(x)=\frac{1}{3\, \Phi\left(\frac{1}{3}\right)} \ \ \hbox{for}\ 0\leq x\leq 3, \qquad
g_{\text{crit}}(x)=\frac{1}{x\, \Phi\left(\frac{1}{x}\right)} \ \  \hbox{for}\  x\geq 3.
\end{equation}

\paragraph{Symmetry $\boldsymbol{x\leftrightarrow 9/x}$.} As discussed in Remark~\ref{rem:sym}, the quantity $R_1(g,u)$
is symmetric under the exchange $u\leftrightarrow 3g$, namely, writing $u=x\, g$,
\begin{equation}
R_1(g, x\, g)=R_1\left(\frac{x\, g}{3},3g\right).
\end{equation}
Let us introduce
\begin{equation}
P_N(x)=[g^N] R_1(g,x\, g).
\end{equation}
Recall that, for $N\geq 1$, the quantity $2 P_N(x)$ is the canonical partition function of planar stuffed quadrangulations
which are both rooted (with a marked edge) and pointed \emph{in the root block} (with an extra marked vertex 
\emph{in the gasket}), 
with a total of $N$ cells (quadrangles or annuli) and a weight $x$ per annulus. 
From the above symmetry relation, we deduce the identity
\begin{equation}
P_N(x)=\left(\frac{x}{3}\right)^NP_N\left(\frac{9}{x}\right). 
\end{equation}
Since $P_N(x)$ and $M_N(x)$ clearly have the same exponential growth, we obtain that
\begin{equation}
g_{\text{crit}}(x)=\frac{3}{x}\, g_{\text{crit}}\!\left(\frac{9}{x}\right),
\label{eq:symgcrit}
\end{equation}
a property which can be checked directly from the explicit expressions \eqref{eq:gcritsub} and \eqref{eq:gcritsup}.

\paragraph{Density of annuli.}
The density of annuli among all cells in rooted planar stuffed quadrangulations is given by
\begin{equation}
\frac{1}{N\, M_N(x)}\times  x \frac{d}{dx} M_N(x) \underset{N\to \infty}{\rightarrow} - x \frac{d}{dx} \log g_{\text{crit}}(x) =: \varphi(x),
\end{equation}
where, from \eqref{eq:gcritsub} and \eqref{eq:gcritsup},
\begin{equation}
\varphi(x)=\frac{2x}{9+x} \ \ \hbox{for}\ 0\leq x\leq 3, \qquad
\varphi(x)=\frac{x-1}{1+x}\ \ \  \hbox{for}\  x\geq 3.
\label{eq:annulidensity}
\end{equation}
Note that, due to the symmetry \eqref{eq:symgcrit}, we have $\varphi(x)+\varphi(9/x)=1$, and in particular
$\varphi(3)=1/2$: half of the cells are annuli at the  $x=3$ transition point.

\paragraph{Order parameter.} The average size of a block (defined as its \emph{number of quadrangles}) 
in rooted planar stuffed quadrangulations 
of fixed total size $N$  (defined as its \emph{number of cells}) 
is given by the expectation value of $(N-k)/(k+1)$ if $k$ is the number of annuli (hence $k+1$ is the number of blocks). 
From the above result, 
it is equal at leading order to
\begin{equation}
\lim_{N\to \infty} \frac{N M_N(x) -x \frac{d}{dx} M_N(x)}{x \frac{d}{dx} M_N(x)+M_N(x)} = \frac{1- \varphi(x)}{\varphi(x)},
\end{equation}
hence remains finite on both sides of the $x=3$ transition point, and equal to $1$ at this transition point. 

This is to be contrasted with the average size $\mathbb{E}_N[N_{\text{root}}]$ \emph{of the root block} in rooted planar stuffed quadrangulations 
of fixed size $N$, which, as we shall now see,  provides a good order parameter 
\begin{equation}
\psi(x):= 
\lim_{N\to \infty} \frac{\mathbb{E}_N[N_{\text{root}}]}{N},
\end{equation}
which is non-zero for $0\leq x <3$, vanishes 
at $x=3$ and remains zero for $x>3$. Indeed, recall that $2 P_N(x)$ enumerates planar rooted stuffed quadrangulations
with an additional marked vertex \emph{in the root block}. If the root block has size $N_{\text{root}}$, it has 
by definition $N_{\text{root}}$ quadrangles, hence exactly $N_{\text{root}}+2$ vertices (independently of the
number $k_{\text{root}}$ of diangles in the root block).
We deduce that
\begin{equation}
\mathbb{E}_N[N_{\text{root}}]=2\frac{P_N(x)}{M_N(x)}-2.
\end{equation}
From \eqref{eq:Rofzeta}, we may write the following contour integral expression for $P_N(x)$, similar
to that, \eqref{eq:MNoint}, for $M_N(x)$: 
\begin{equation}
P_N(x)=\frac{1}{2\text{i}\pi N}\oint\frac{d\zeta}{\zeta^{N}} R'(\zeta)\Phi^N(\zeta),
\quad R(\zeta)=1+x\, \zeta(1-\zeta)+3\zeta.
\end{equation}
We immediately deduce that
\begin{equation}
\mathbb{E}_N[N_{\text{root}}] \underset{N\to \infty}{\rightarrow} 2\, \frac{R'(\zeta^*)}{F'(\zeta^*)}-2
\label{eq:naive}
\end{equation}
provided $F'(\zeta^*)\neq 0$. This is the case for $x>3$, where $\zeta^*=1/x$ so that 
$R'(\zeta^*)=1+x$ and $F'(\zeta^*)=(x-3)(1+x)/x$, and therefore
\begin{equation}
\mathbb{E}_N[N_{\text{root}}] \underset{N\to \infty}{\rightarrow} \frac{6}{x-3},
\end{equation}
hence
\begin{equation}
\psi(x) 
=0, \quad x>3.
\end{equation}
For $0\leq x\leq 3$, we must take  $\zeta^*=1/3$ in which case $R'(\zeta^*)=(9+x)/3$ while $F'(\zeta^*)=0$, 
so that the naive expression  \eqref{eq:naive} does not hold. In that case, 
we may perform on \eqref{eq:MNoint} an integration by parts, and write the contour integral as 
\begin{equation}
\begin{split}
M_N(x)&=-\frac{1}{2\text{i}\pi N(N+1)}\oint d\zeta
\left(\frac{\Phi(\zeta)}{\zeta}\right)^{N+1} \left(\frac{F'(\zeta)}{\left(\frac{\Phi(\zeta)}{\zeta}\right)'}\right)'\\
&= \frac{1}{N+1}\times 
\frac{1}{2\text{i}\pi N}\oint\frac{d\zeta}{\zeta^{N}} G(\zeta) \Phi^N(\zeta), \quad G(\zeta):=-\frac{\Phi(\zeta)}{\zeta}  \left(\frac{F'(\zeta)}{\left(\frac{\Phi(\zeta)}{\zeta}\right)'}\right)'. \\
\end{split}
\end{equation}
Now we obtain $G(\zeta^*)=(2/3)((9+x)/(3-x))^2$ at $\zeta^*=1/3$ so that
\begin{equation}
\mathbb{E}_N[N_{\text{root}}] \underset{N\to \infty}{\sim} N \frac{2 R'(\zeta^*)}{G(\zeta^*)},
\end{equation}
hence
\begin{equation}
\psi(x)=\frac{2 R'(\zeta^*)}{G(\zeta^*)}=\frac{(3-x)^2}{9+x}, \quad 0\leq x\leq 3,
\label{eq:rootsize}
\end{equation}
which decreases from the value $1$ at $x=0$ to the value $0$ at $x=3$. Compared with the density 
$1-\varphi(x)=(9-x)/(9+x)$ of quadrangles, the root block contains, for $0\leq x\leq 3$, a proportion $(3-x)^2/(9-x)$ of all
the quadrangles. 

\newpage
\bibliographystyle{plain}
\bibliography{OnStuffed}
\end{document}